\RequirePackage{float}

\documentclass[pdflatex,sn-nature]{sn-jnl}
\usepackage{graphicx}
\usepackage{amsmath,amssymb}
\usepackage{url}
\usepackage{hypcap}
\usepackage{bookmark}
\usepackage{microtype}
\usepackage{needspace}
\usepackage{xcolor}
\definecolor{linkblue}{RGB}{19,75,142}
\usepackage{etoolbox}
\patchcmd{\normalsize}{10bp}{10.95pt}{}{}
\patchcmd{\normalsize}{12bp}{14pt}{}{}

\hypersetup{bookmarksopenlevel=1,linkcolor=linkblue,citecolor=linkblue,urlcolor=linkblue}
\renewcommand{\figurecaptionfont}{\normalfont\fontfamily{\rmdefault}\fontsize{8.5}{10.5}\selectfont}
\begin{document}
\hypersetup{pdftitle={Physical learning in robotic mechanisms via isostatic equilibrium propagation},pdfauthor={Tie Mei and Marc Serra-Garcia}}

\pdfbookmark[0]{Main article}{main}

\title{Physical learning in robotic mechanisms via isostatic equilibrium propagation}

\author[1]{\fnm{Tie} \sur{Mei}}
\author*[1]{\fnm{Marc} \sur{Serra-Garcia}}\email{M.SerraGarcia@amolf.nl}
\affil*[1]{\orgname{AMOLF}, \orgaddress{\street{Science Park 104}, \postcode{1098 XG} \city{Amsterdam}, \country{the Netherlands}}}

\abstract{Robotic mechanisms transform simple linear or rotary motions into complex trajectories. These trajectories are determined by geometric parameters, such as link lengths, which are typically optimized through simulation or trial and error and fixed upon fabrication. Here, we show how a mechanism can learn a desired trajectory after fabrication through a local learning rule that can be physically implemented using latched springs. Experiments on linkage–hinge networks, together with small-deformation theory, reveal the underlying learning mechanism: link deformations align with the negative loss gradient in the link-length space. By studying how credit assignment signals propagate through the material, we identify structural motifs that enhance learning and demonstrate how the principle extends to complex tasks such as nonlinear classification and motion generation. These results establish physical learning as a novel mechanism to mitigate model-reality gaps in robotic mechanisms, by allowing the structure to physically adapt in response to external error signals.}
\maketitle
\makeatletter
\let\@oddhead\@empty
\let\@evenhead\@empty
\makeatother

Robotic motion is ultimately determined by mechanisms. Although most actuators generate only simple linear or rotary outputs, mechanisms, typically composed of links and joints, transform these primitive motions into task-level trajectories, force transmission patterns, and environmental interactions \cite{craig2005introduction,murray1994mathematical}. Mechanism motion forms the structural interface between actuation and physical action, shaping the reachable workspace, compliance, efficiency, and robustness of the robot. Despite this foundational role, mechanisms in conventional robots are generally geometrically fixed once designed: they execute prescribed kinematic transformations but do not refine their structure through repeated task execution. Even in platforms such as soft robots \cite{rus_design_2015,chen2025advancing,comoretto_physical_2025} and reconfigurable robots \cite{murata_m-tran_2002,Belke2023}, adaptability arises primarily from pre-engineered material properties or discrete structural reconfiguration.

In contrast, biological bodies are not mechanically static. Muscles can be strengthened under repeated load \cite{fluck_functional_2006}, and bones remodel in response to stress \cite{frost1994wolffs}. Adaptation occurs not only in neural circuits but directly within the physical structure itself. Importantly, it unfolds during natural operation rather than through an external optimization loop. The body improves as it acts, revealing a form of learning intrinsic to the physical structure.

\Needspace{8\baselineskip}

Such adaptability could enable a robot to perform multiple tasks and reduce the gap between a model and the real system by training in situ under forces exerted by the environment. Such adaptability would be particularly valuable in complex operating environments, where the optimal mechanism geometry is difficult to determine in advance \cite{nygaard2021real}, and in microscale robotic systems, where fabrication imperfections can hinder the realization of intended functions \cite{perez2011microrobot}. In both cases, robots could refine their physical structures in situ to meet task demands.

Existing robotic learning paradigms remain predominantly computational: processors \cite{wan_survey_2021,makoviychuk2021isaac,sandamirskaya_neuromorphic_2022} evaluate objectives, execute optimization algorithms \cite{kober_reinforcement_2013,ravichandar_recent_2020,schuman2022opportunities}, and update internal parameters, while the physical structure merely implements the resulting commands. In a conventional linkage, for example, training can change the control policy while the link lengths remain fixed.

Recent advances in physical learning \cite{stern_learning_2023} suggest that physical systems can, in principle, follow learning rules analogous to neural-network optimization. Representative strategies include directed aging \cite{pashine_directed_2019,hexner_effect_2020}, equilibrium propagation \cite{scellier_equilibrium_2017,wang_training_2024}, coupled learning \cite{stern_supervised_2021,altman_experimental_2024}, and in situ backpropagation \cite{li_training_2024}. In mechanical backpropagation, updates depend on both forward and adjoint elongations. In equilibrium propagation and coupled learning, updates depend on the difference between two states. A recent study, for example, demonstrated that robotic metamaterials can learn complex shape changes through local electronic feedback loops that adjust the effective stiffness of motorized hinges according to a contrastive learning rule~\cite{du2026metamaterials}.

Here, we introduce isostatic equilibrium propagation (IEP), a self-contained physical learning principle directly embedded in mechanism motion. In IEP, task errors are encoded as mechanical loads applied at the boundaries of the mechanism. Under these loads, internal force redistribution induces geometric adjustments along mechanically admissible deformation modes. Because learning is encoded in changes to the rest lengths of the links, IEP requires no active springs or electronic control of local stiffnesses. For small deformations and equal axial stiffnesses of the adjustable links, retaining these adjustments implements gradient descent on a task-defined loss function through physical interactions. For a prescribed input, each adjustable link is at its rest length in the unloaded (free) state, so the strain difference that drives the update is simply the strain in the loaded state. Parameter updates therefore require no external memory, staged state comparison, or digital gradient computation.

Within this framework, learning is embedded in the same mechanical processes that generate motion: the mechanism adapts as it operates. We experimentally demonstrate that IEP-enabled mechanisms can acquire basic logic operations through repeated loading rather than explicit geometric programming. To expand the range of learnable functions, we further introduce a functionally complete mechanical architecture designed to promote uniform force propagation across the network. This structural design regulates gradient transmission, mitigating exploding and vanishing gradients \cite{bengio_learning_1994} during the training of multilayer mechanical networks. We demonstrate the versatility of this architecture through nonlinear motion design and pattern classification tasks, establishing IEP as a general physical learning principle for adaptive robotic mechanisms.

\clearpage

\section*{Results}
\addcontentsline{toc}{section}{Results}

\subsection*{Physical learning in robotic mechanisms}
\addcontentsline{toc}{subsection}{Physical learning in robotic mechanisms}

\begin{figure}[H]
    \capstart
    \centering
    \includegraphics[width=\linewidth]{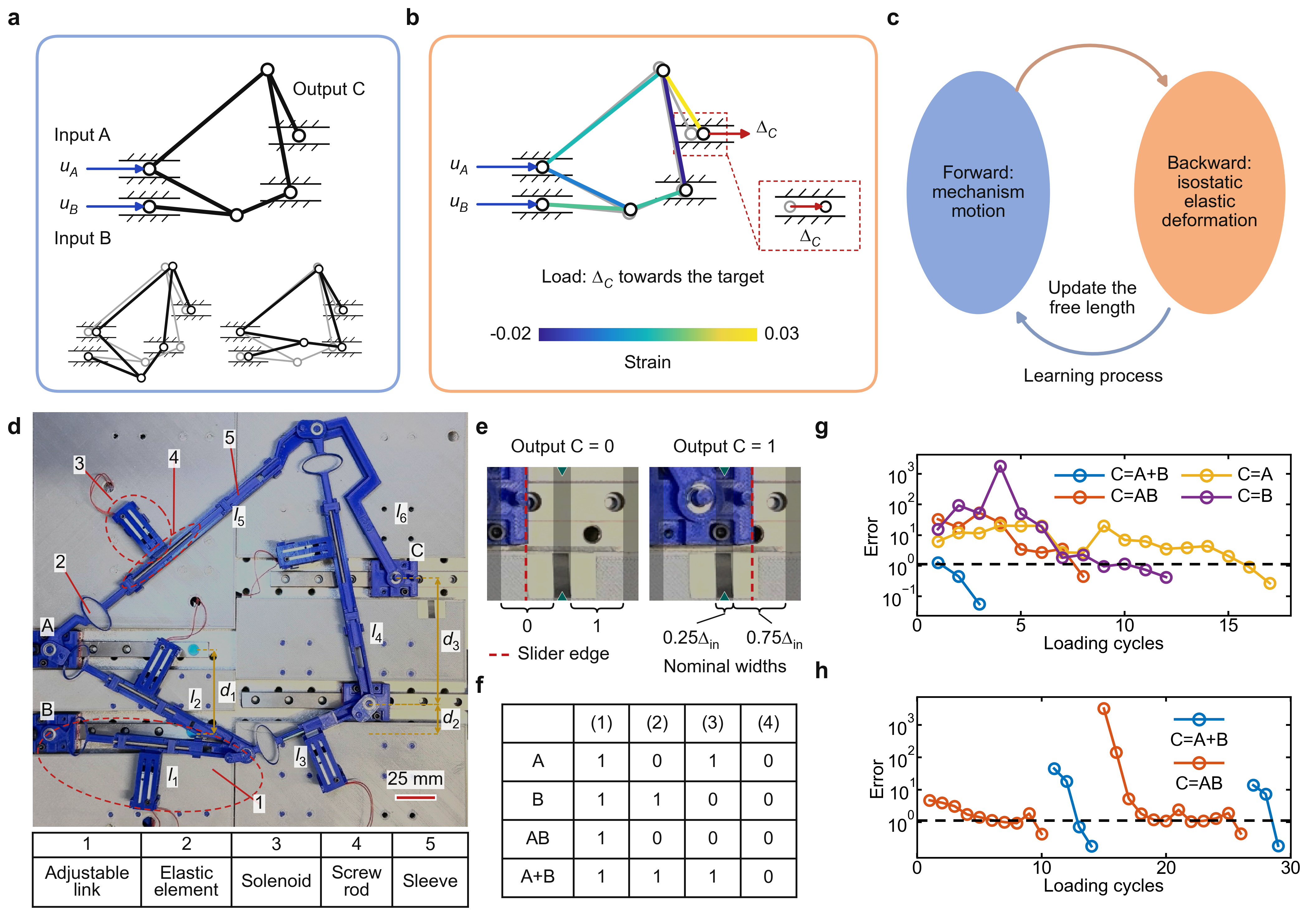}
    \caption{
        \textbf{The self-learning process in an isostatic mechanism network and its experimental realization.}
        (\textbf{a}) Forward step: kinematic motion of a linkage–hinge network with two floppy modes under prescribed inputs.
        (\textbf{b}) Isostatic backward step: the inputs are fixed, rendering the network isostatic; an external load drives the output toward its target, inducing distributed deformation.
        (\textbf{c}) Physical learning cycle: alternating free kinematic motion and force-balanced isostatic deformation updates the geometry.
        (\textbf{d}) Experimental implementation of the self-learning mechanism network.
        (\textbf{e}) Definition of binary output regions.
        (\textbf{f}) Realized logic operations for binary inputs A and B.
        (\textbf{g}) Error per loading cycle in four independent training experiments. The dashed line at 1.125 gives the reference value when all four outputs lie on their target boundaries.
        (\textbf{h}) Error as one mechanism learns AND, OR, AND, and OR in succession.
        }
    \label{fig:fig1}
    \addcontentsline{toc}{subsubsection}{Fig. 1}
\end{figure}

We study physical learning in robotic mechanisms using a network of links and hinges as a representative example. The geometric constraints of the mechanism define a deterministic mapping from input displacements to output response. Our analysis focuses on how this input–output mapping can evolve through physical interaction. Consider the linkage–hinge network in Fig.~\ref{fig:fig1}a, which possesses two degrees of freedom corresponding to the two floppy modes shown at the bottom. Input nodes A and B and output node C are constrained to move horizontally. Once the input displacements are prescribed, geometric compatibility uniquely determines the network configuration within its operating range, fixing the position of node C.

Adaptation emerges when the same structure is exposed to mechanical imbalance. Once the configuration is established, holding the inputs fixed renders the network isostatic. We then impose a displacement \(\Delta_{\mathrm{C}}\) at C toward its prescribed target position (Fig.~\ref{fig:fig1}b). In this statically determinate state, the force is redistributed throughout the network, inducing elastic deformation in the load-bearing links. Allowing these distributed strains to modify the stress-free lengths of the adjustable links through a latched spring mechanism reshapes the geometry of the structure and changes subsequent motions.

The mechanism thus alternates between free motion under prescribed inputs and force-balanced deformation under output loading (Fig.~\ref{fig:fig1}c). In the first regime, the current input–output mapping is revealed. In the second, force transmission encodes the output mismatch as a spatial pattern of elastic strain. Repeated interactions progressively reshape the structure, so that the desired behavior becomes embedded in its geometry. In analogy to neural network optimization, free motion plays the role of forward propagation, while force-balanced loading transmits error information backward through mechanical equilibrium. We call this process isostatic equilibrium propagation (IEP).

The experimental mechanism (Fig.~\ref{fig:fig1}d) consists of five adjustable links of the same nominal axial stiffness and one fixed-length link. Each adjustable link comprises a sleeve, an elastic element and a solenoid-actuated locking mechanism with two threaded rods (Supplementary Fig.~\ref{figS1}b). The locking principle is similar to the one in~\cite{chen2026physical}.
During forward propagation, the unpowered solenoids lock the links at their current stress-free lengths. Once the links deform under output loading, we briefly energize the solenoids to release the threaded rods. The strain partially relaxes before the links re-lock at new stress-free lengths, converting elastic deformation into a permanent geometric update. We applied the output displacement manually (Supplementary Video~\hyperref[sv:1]{1}) and then by stepper motor for quantitative measurements.

Mechanical systems can implement reprogrammable logic~\cite{mei_mechanical_2021,mei_-memory_2023} and classify speech signals~\cite{dubcek_sensor_2024}. We chose logic gates as a simple benchmark to test whether a mechanism can learn a function without a geometry designed specifically for that function.
Input displacements of 0 and \(\Delta_{\mathrm{in}}=20\)~mm encode binary 0 and 1, respectively. We read the output from the right edge of the slider at C, using two target regions of width \(0.75\Delta_{\mathrm{in}}\) each (Fig.~\ref{fig:fig1}e). If the edge falls outside the target region, we displace C by \(0.3\Delta_{\mathrm{in}}\) toward it, translating logical error into mechanical imbalance. Each loading cycle covers all four input combinations (Fig.~\ref{fig:fig1}f).

Figure~\ref{fig:fig1}g compares four independent experiments. Starting from the same nominal link lengths, we trained the mechanism on four mappings, \(C=A+B\) (OR), \(C=AB\) (AND), \(C=A\) or \(C=B\). For each input case \(i\), we obtained the normalized, aligned output \(\tilde C_i\) from video measurements using a constant offset determined from the final cycle of each recording (\hyperref[sec:setup]{Methods}). We define the deviation as \(d_i=|\tilde C_i-T_i|\), where \(T_i\in\{0,1\}\) is the corresponding truth-table target. The error per loading cycle is
\(E=\sum_{i=1}^{4}d_i^2[1+\exp(10(d_i-3/8))]\).
An individual output is within its target region when \(d_i\leq 3/8\). In the final cycle of each experiment, all four aligned outputs met this criterion (Supplementary Video~\hyperref[sv:2]{2}).

The same mechanism was trained successively on AND (cycles 1–10), OR (11–14), AND (15–26) and OR (27–29) (Fig.~\ref{fig:fig1}h and Supplementary Video~\hyperref[sv:3]{3}). A separate offset was determined from the final cycle of each stage. In every stage, the final cycle had a lower error than the first, with all four outputs meeting the target criterion. IEP thus enables functional reprogramming without structural redesign or external computation of individual link-length updates.

\Needspace{.36\textheight}

\subsection*{Output loading guides learning}
\addcontentsline{toc}{subsection}{Output loading guides learning}

In the experiments in Fig.~\ref{fig:fig1}, displacing the output slider toward its target caused some links to extend and others to contract. To understand how these coordinated deformations contribute to learning, we consider the isostatic configuration obtained by holding the inputs fixed. Let \(\mathbf J=\partial\mathbf x_{\mathrm O}/\partial\mathbf l\) denote the sensitivity of the output position to the lengths of the adjustable links. By the chain rule, the loss gradient with respect to these lengths is \(\nabla_{\mathbf l}\mathcal L=\mathbf J^\top\nabla_{\mathbf x_{\mathrm O}}\mathcal L\). The principle of virtual work gives the same operator a mechanical interpretation. Specifically, \(\mathbf J^\top\) maps an applied output force \(\mathbf F_{\mathrm O}\) to the axial forces in the adjustable links. When these links share the same axial stiffness \(k\), their small elastic length changes are \(\Delta\mathbf l=\mathbf J^\top\mathbf F_{\mathrm O}/k\).
Choosing the output force proportional to the negative loss gradient at the output therefore gives
\begin{equation}
\mathbf F_{\mathrm O}=-\alpha k\,\nabla_{\mathbf x_{\mathrm O}}\mathcal L
\quad\Longrightarrow\quad
\Delta\mathbf l=-\alpha\,\nabla_{\mathbf l}\mathcal L,
\end{equation}
where \(\alpha>0\) sets the update magnitude. The full derivation is given in \hyperref[sec:derivation]{Methods}.

Once \(k\) and \(\alpha\) are specified, the output force can be prescribed without measuring the internal node positions or computing an update for each link. The current geometry determines how the applied force is transmitted through the mechanism and how much each link extends or contracts. These extensions and contractions together form a deformation vector along the negative loss gradient in link-length space. The same output-loading rule can therefore be used across isostatic mechanisms with different geometries and topologies.

The same link deformations can also be produced by prescribing an output displacement. A natural choice of loss is the elastic energy required to displace the output from its current position \(\mathbf x_{\mathrm O}\) to its target \(\mathbf x_{\mathrm O}^{t}\). For this choice of loss, the equivalent displacement-loading rule in the small-deformation regime reduces to (\hyperref[sec:derivation]{Methods})
\begin{equation}
\Delta\mathbf x_{\mathrm O}=\alpha k\,(\mathbf x_{\mathrm O}^{t}-\mathbf x_{\mathrm O}).
\label{eq:output-displacement}
\end{equation}
Training therefore requires only the current and target output positions, with no need to reconstruct the internal geometry or evaluate the loss gradient explicitly. The experiments in Fig.~\ref{fig:fig1} followed the direction prescribed by this rule, applying a fixed displacement increment whenever the slider lay outside its target region.

To test the predicted relation between output loading and gradient descent, we numerically trained the six-bar mechanism in Fig.~\ref{fig:fig1}a to perform AND. We compared the theoretical gradient-descent trajectory for the local elastic-energy loss, obtained from the linearized kinematics, with three IEP trajectories computed from nonlinear equilibrium at output displacements of \(0.02\), \(0.10\) and \(0.50\,\Delta_{\mathrm{in}}\) toward the target. All four trajectories used the same initial geometry, random input sequence and update norm (\hyperref[sec:simulation]{Methods}).

\Needspace{.68\textheight}

\begin{figure}[H]
    \capstart
    \centering
    \includegraphics[width=\linewidth]{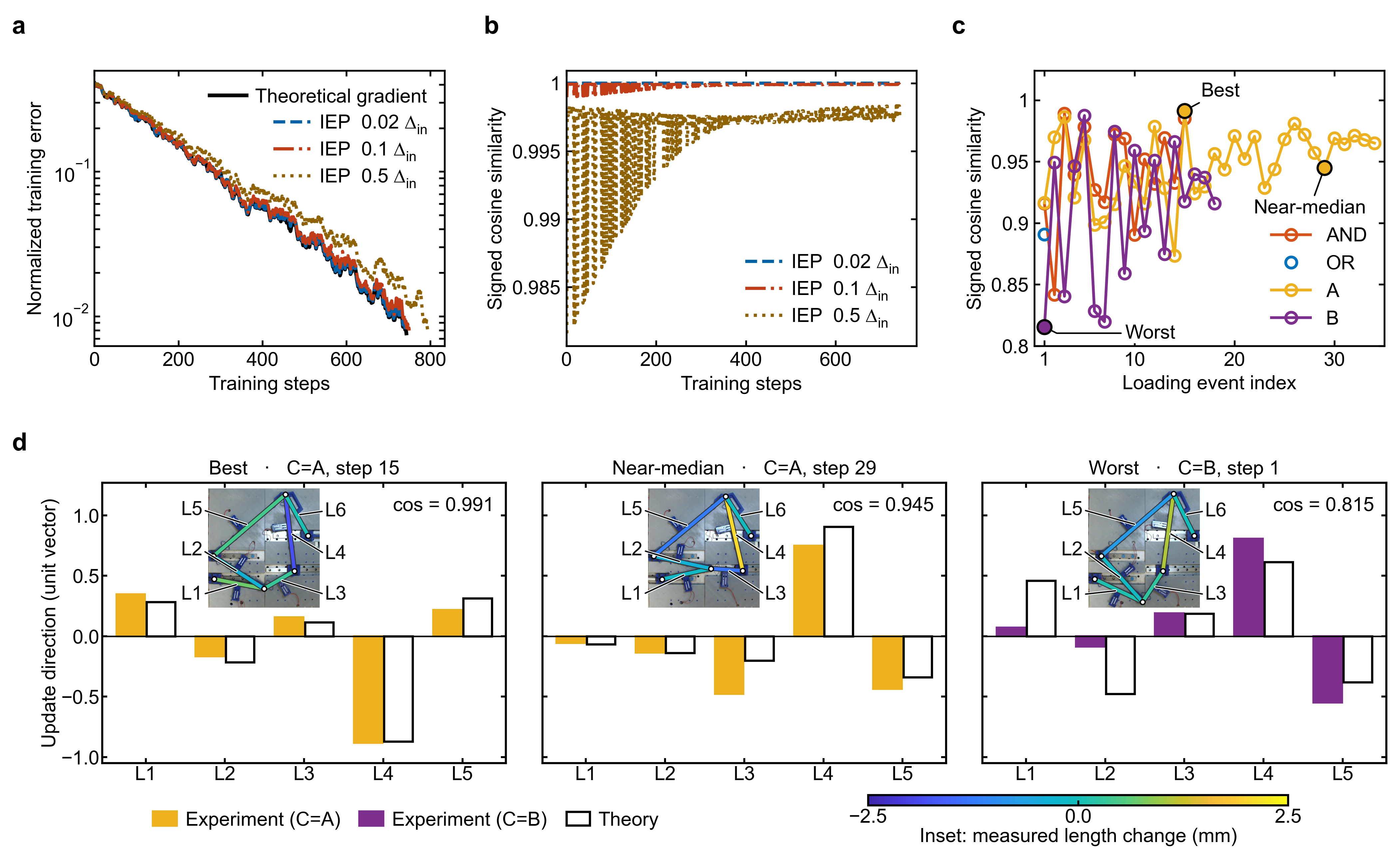}
    \caption{\textbf{Equivalence between isostatic equilibrium propagation and gradient descent.}
        (\textbf{a}) Normalized AND training error for the theoretical gradient and for IEP at three output-loading amplitudes of \(0.02\), \(0.10\) and \(0.50\,\Delta_{\mathrm{in}}\). The four trajectories use the same initial geometry, input sequence and update norm.
        (\textbf{b}) Signed cosine similarity between the predicted descent direction and the IEP deformation. At each step of the theoretical trajectory, all three loads are applied independently to the same pre-load configuration.
        (\textbf{c}) Signed cosine similarity between the measured link deformation and the theoretical descent direction for each loading event in the four experiments shown in Fig.~\ref{fig:fig1}g. The AND, OR, \(C=A\) and \(C=B\) experiments contributed 15, 1, 34 and 18 loading events, respectively. Filled markers indicate the examples in d.
        (\textbf{d}) Link-by-link comparison for the three events marked in c, corresponding to the highest, near-median and lowest cosine similarities. These are event 15 of the \(C=A\) experiment (0.991), event 29 of the \(C=A\) experiment (0.945, ranked 35th among 68 events in ascending order) and event 1 of the \(C=B\) experiment (0.815), respectively. Filled and open bars show the normalized components of the measured deformation and theoretical descent direction, respectively, for the five adjustable links (\(L_1\)–\(L_5\)). Inset colors show the measured length changes (mm) of all six links from the pre-load to the held configuration.
    }
    \label{fig:fig2}
    \addcontentsline{toc}{subsubsection}{Fig. 2}
\end{figure}

Figure~\ref{fig:fig2}a compares the four training trajectories using the normalized squared output error over all four input pairs. The theoretical trajectory reached the threshold \(E\leq0.008\) after 743 updates. The IEP trajectories reached it after 743, 750 and 794 updates, respectively, in order of increasing loading amplitude.

To isolate the effect of loading amplitude on the update direction, we applied all three output displacements independently to the same pre-load configuration before each theoretical update (Fig.~\ref{fig:fig2}b). Across the 743 configurations, the minimum signed cosine similarities between the resulting deformation and the predicted descent direction were 0.99996, 0.99896 and 0.98160, respectively. Thus, even the largest imposed displacement (half the input stroke) produced a deformation closely aligned with the predicted direction.

For each loading event in the four recordings used in Fig.~\ref{fig:fig1}g, we calculated the signed cosine similarity between the measured deformation of the five adjustable links and the theoretical descent direction for the measured pre-load geometry and corresponding target (\hyperref[sec:fig2measurement]{Methods}). Across all 68 events, the cosine similarity ranged from 0.815 to 0.991, with a pooled median of 0.944 (Fig.~\ref{fig:fig2}c).

Figure~\ref{fig:fig2}d shows how individual links contributed to this agreement for three representative loading events. Fabrication tolerances can lead to differences in link stiffness, and friction, damping and clearance in the assembled joints can affect the response to loading. Despite these sources of variation, even in the event with the lowest similarity, all five links extended or shortened as predicted, although \(L_1\) and \(L_2\) contributed less to the normalized deformation vector than predicted. Together, these results provide quantitative evidence that IEP generates coordinated link deformations that guide link-length updates along the gradient-descent direction, establishing a theoretical foundation for self-learning in mechanism networks.

\subsection*{Force transmission and learning}
\addcontentsline{toc}{subsection}{Force transmission and learning}

An output force can encode the error gradient, and force balance distributes this load among the links, producing a deformation aligned with the predicted descent direction. We therefore examine how force transmission between connected units affects learning across the network.

\begin{figure}[H]
    \capstart
    \centering
    \includegraphics[width=\linewidth]{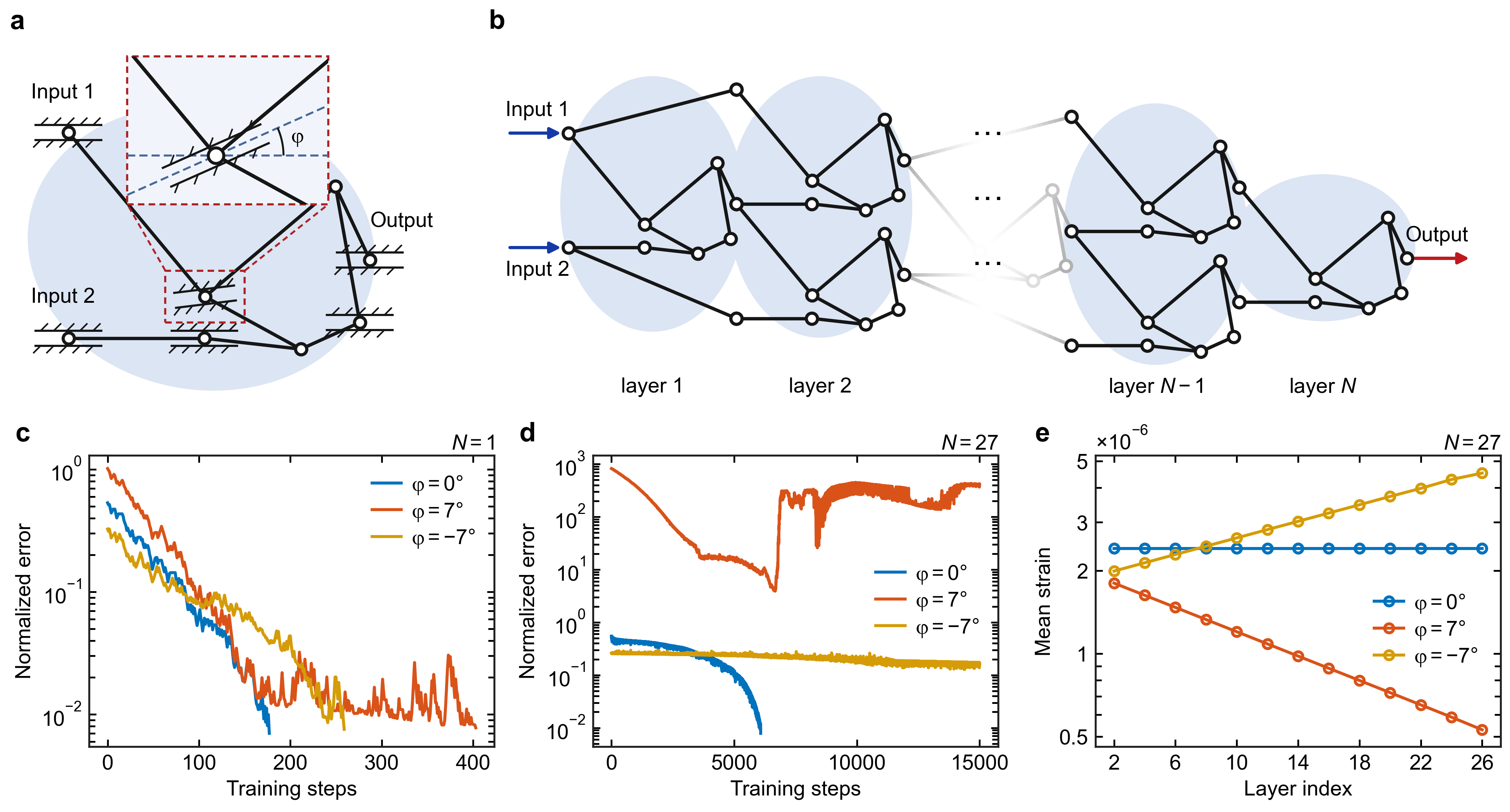}
    \caption{\textbf{Guide-rail orientation shapes force transmission and learning across coupled units.}
    (\textbf{a}) Basic unit with two inputs, one output and a guide rail inclined at an angle \(\varphi\). The design process of the basic unit is illustrated in Supplementary Fig.~\ref{figS2}. Alternative unit topologies are also possible, as demonstrated by the five-link mechanism and its learned logic functions in Supplementary Fig.~\ref{figS3}.
    (\textbf{b}) A mechanism network composed of \(N\) serially connected layers of basic units, with the inputs on the left and the output on the right.
    (\textbf{c}, \textbf{d}) Normalized training error for the AND operation at three guide-rail angles (\scalebox{0.8}{\normalsize\(\varphi=0^\circ\)}, \scalebox{0.8}{\normalsize\(+7^\circ\)} and \scalebox{0.8}{\normalsize\(-7^\circ\)}) in a single-layer network (c) and a 27-layer network (d).
    (\textbf{e}) Mean signed axial strain of the 16 links in each even-numbered layer of the 27-layer network during a separate diagnostic load. Both inputs were held at zero, and the output was displaced by \(0.02\Delta_{\mathrm{in}}\) toward the position corresponding to logic~1. The axial strain of each link was calculated by dividing its change in length by its initial length, taking extension as positive.}
    \label{fig:fig3}
    \addcontentsline{toc}{subsubsection}{Fig. 3}
\end{figure}

The basic unit in Fig.~\ref{fig:fig3}a is geometrically similar to the mechanism in Fig.~\ref{fig:fig1}, with two additional links on the input side to prevent interference between adjacent units (Supplementary Fig.~\ref{figS2} and Supplementary Note~\hyperref[sn:1]{1}). Repeating the basic unit gives a network of \(N\) serially connected layers (Fig.~\ref{fig:fig3}b). To vary force transmission, we rotated one of the guide rails in each unit by an angle \(\varphi\).

In simulations, a single unit learned AND at all three guide-rail angles, \(\varphi=0^\circ\), \(+7^\circ\) and \(-7^\circ\) (Fig.~\ref{fig:fig3}c). In the 27-layer network, however, learning depended strongly on the angle (Fig.~\ref{fig:fig3}d). At \(0^\circ\), the normalized training error fell below 0.008 after 6,080 steps. At \(+7^\circ\), the error fluctuated sharply, whereas at \(-7^\circ\), learning stalled. Both tilted networks remained above the threshold after more than twice as many steps.

To understand these differences, we traced how a separate output load propagated through the 27-layer network (Fig.~\ref{fig:fig3}e). As all links have the same axial stiffness, their extensions are proportional to the forces they carry. From output to input, the mean axial strain in even-numbered layers remained nearly constant at \(0^\circ\), increased at \(+7^\circ\) and decreased at \(-7^\circ\). The ratio of mean strain in layer~2 (near the inputs) to that in layer~26 (near the output) was approximately 1.00, 3.41 and 0.44, respectively.

Tilting the guide rail introduces a horizontal component of the constraint reaction, changing the load transmitted from one unit to the next. These changes accumulate as the load propagates from the output toward the inputs. Since elastic deformations determine the link-length updates, this progressive amplification or attenuation of the load is analogous to exploding or vanishing gradients in neural networks trained by backpropagation~\cite{bengio_learning_1994}.

At \(\varphi=+7^\circ\), load amplification can produce disproportionately large link-length updates in layers near the inputs. Each loading step addresses one input pair, but the resulting change in geometry affects the output for all four pairs. An adjustment that reduces the mismatch for the selected pair can therefore increase it for others, causing sharp fluctuations in the training error.
At \(\varphi=-7^\circ\), little of the corrective load reaches the units near the inputs, even when the output still deviates appreciably from its target. Their link lengths then change only slightly with each loading step, helping explain why training stalls.

At \(\varphi=0^\circ\), the guide rails do not exert a horizontal reaction force, allowing the corrective load to reach distant units without systematic amplification or attenuation. We refer to this as the \emph{uniform-force design principle}.

\subsection*{Organizing mechanism networks for logic, motion design, and classification}
\addcontentsline{toc}{subsection}{Organizing mechanism networks for logic, motion design, and classification}

The uniform-force design principle provides a way to transmit the learning signal across a mechanism network. The range of functions the network can learn, however, depends on how its units are organized. At \(\varphi=0^\circ\), all guide rails permit horizontal motion (Fig.~\ref{fig:fig3}a). A common horizontal translation preserves both the link lengths and the rail constraints. Advancing both inputs by one stroke therefore translates the output by the same stroke. If the output at \((0,0)\) defines binary~0, the output at \((1,1)\) must be binary~1. Only the outputs at \((0,1)\) and \((1,0)\) remain free, leaving four possible functions, \(C=AB\), \(C=A+B\), \(C=A\) and \(C=B\). Connecting such units in series preserves this constraint.

\Needspace{.8\textheight}

\begin{figure}[H]
    \capstart
    \centering
    \includegraphics[width=0.88\linewidth]{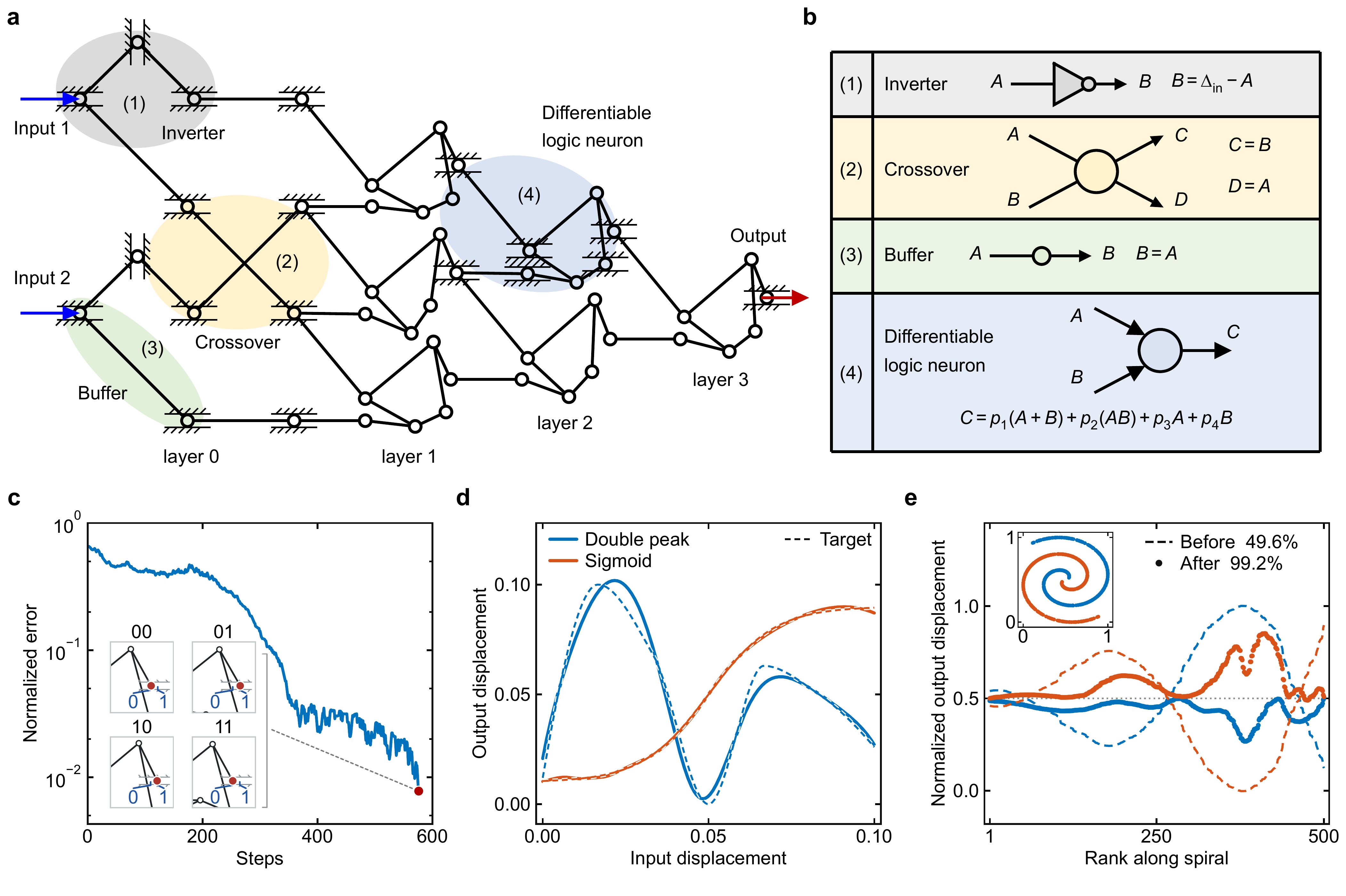}
    \caption{\textbf{From XOR to motion design and pattern recognition in mechanical networks.}
    (\textbf{a})~Mechanical network inspired by programmable logic arrays. The input preprocessing layer (layer~0) supplies each input displacement in both its original and inverted forms. Successive layers of learnable two-input units combine these signals to realize different Boolean operations.
    (\textbf{b})~The four basic operations used in~(\textbf{a}). The mechanical inverter maps a displacement \(A\) to \(\Delta_{\mathrm{in}}-A\). Crossover and buffer elements route signals between successive layers. In the differentiable logic representation, \mbox{\(p_1\)--\(p_4\)} denote the weights of the four elementary operations OR, AND, \mbox{\(C=A\)} and \mbox{\(C=B\)}, respectively. In the mechanical implementation, the input--output mapping is adjusted through changes in link lengths.
    (\textbf{c})~Normalized training error for XOR. The red dot marks the minimum error. Insets show the trained output linkage for all four input pairs. Blue marks indicate the positions corresponding to logic~0 and~1, and the red pin indicates the output position.
    (\textbf{d})~Learned displacement responses (solid lines) for double-peaked and sigmoid targets (dashed lines), trained independently from the same initial geometry.
    (\textbf{e})~Normalized output displacements for two intertwined spiral classes before training (dashed lines) and at peak training accuracy (points). The inset shows the 1,000 training inputs. Within each class, inputs are ordered from the center of the spiral outwards. The horizontal dotted line marks the decision threshold of \(x_{\mathrm O}/\Delta_{\mathrm{in}}=0.5\).}
    \label{fig:fig4}
    \addcontentsline{toc}{subsubsection}{Fig. 4}
\end{figure}

Inspired by programmable logic arrays~\cite{mano2013digital}, we extended the network beyond these four logic functions by supplying each input displacement in both its original and inverted forms (Fig.~\ref{fig:fig4}a). Even when both external inputs move together, a unit receiving one original and one inverted signal can undergo relative motion, removing the requirement that the output follow their common translation. Crossover and buffer elements (Fig.~\ref{fig:fig4}b) route these complementary signals to successive layers of learnable two-input units with continuously adjustable link lengths. This layered arrangement draws on differentiable logic gate networks~\cite{petersen2022deep,petersen2024convolutional}. Because inversion occurs only in the preprocessing layer, subsequent layers retain the uniform-force design principle.

In simulations, the two-input, one-output network in Fig.~\ref{fig:fig4}a can learn all 16 Boolean functions through IEP. Its ability to implement AND, OR and NOT provides a functionally complete set of operations from which arbitrary Boolean functions can be constructed. Figure~\ref{fig:fig4}c shows XOR as a representative example of a nonlinear logic gate, for which the normalized training error reached 0.00779.

Because input and output displacements are continuous, the same learning rule extends to motion design. Starting from the same initial geometry, we trained a single-input, single-output mechanism separately on a nonmonotonic double-peaked curve and a monotonic sigmoid (Fig.~\ref{fig:fig4}d). Across 1,536 positions along the stroke, the root-mean-square errors normalized by \(\Delta_{\mathrm{in}}\) were 0.0513 and 0.00712, respectively.

\Needspace{.85\textheight}

The output slider can also serve as a mechanical readout for classification. We trained a two-input, single-output network to classify points on two intertwined spirals (Fig.~\ref{fig:fig4}e), with the two input displacements encoding the coordinates of each point. Across the 1,000 training points, classification accuracy increased from 49.6\% at initialization to a peak of 99.2\% (Extended Data Fig.~\ref{fig:ed1}a). Tracking the displacements layer by layer reveals how the network transforms the intertwined spirals into largely distinct ranges of motion at the output node (Extended Data Fig.~\ref{fig:ed1}b,c).

\renewcommand{\figurename}{Extended Data Fig.}
\renewcommand{\thefigure}{\arabic{figure}}
\renewcommand{\theHfigure}{ED\arabic{figure}}
\setcounter{figure}{0}

\begin{figure}[H]
    \capstart
    \centering
    \includegraphics[width=0.94\linewidth]{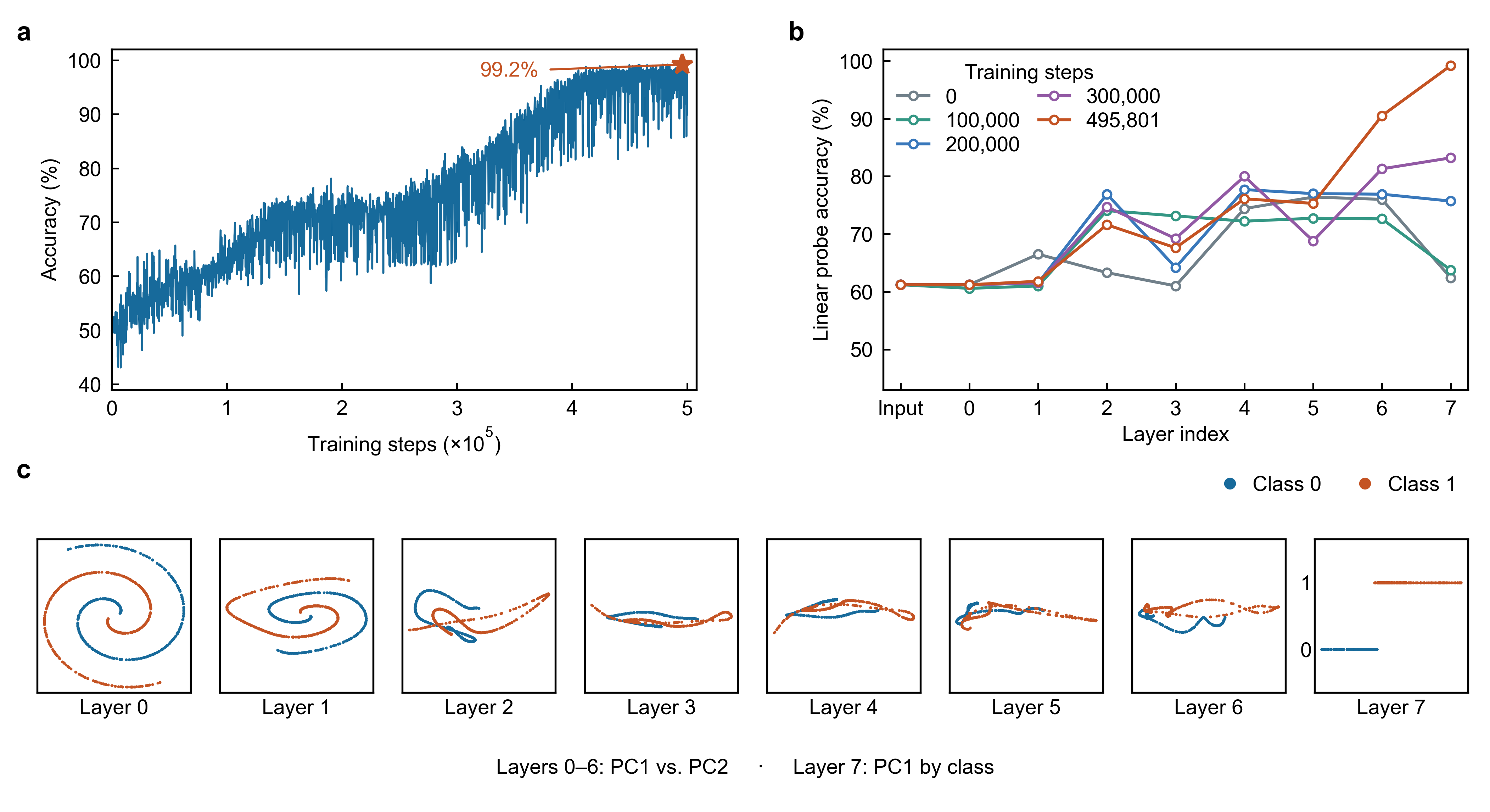}
    \caption{\textbf{Classification of two intertwined spiral curves.}
            (\textbf{a}) Evolution of classification accuracy during training. The star marks the last recorded occurrence of the peak accuracy of $99.2\%$, at step 495,801.
            (\textbf{b}) Linear probe accuracy for the input coordinates and the output displacements of layers 0--7 at five training steps.
            (\textbf{c}) Layer-by-layer representations of the two spiral classes at step 495,801. For layers 0--6, each point shows the first two principal component scores of the layer displacements. For layer~7, horizontal position shows the single principal component, and the two rows indicate class membership.}
    \label{fig:ed1}
    \addcontentsline{toc}{subsubsection}{Extended Data Fig. 1}
\end{figure}

\begin{figure}[H]
    \capstart
    \centering
    \includegraphics[width=0.94\linewidth]{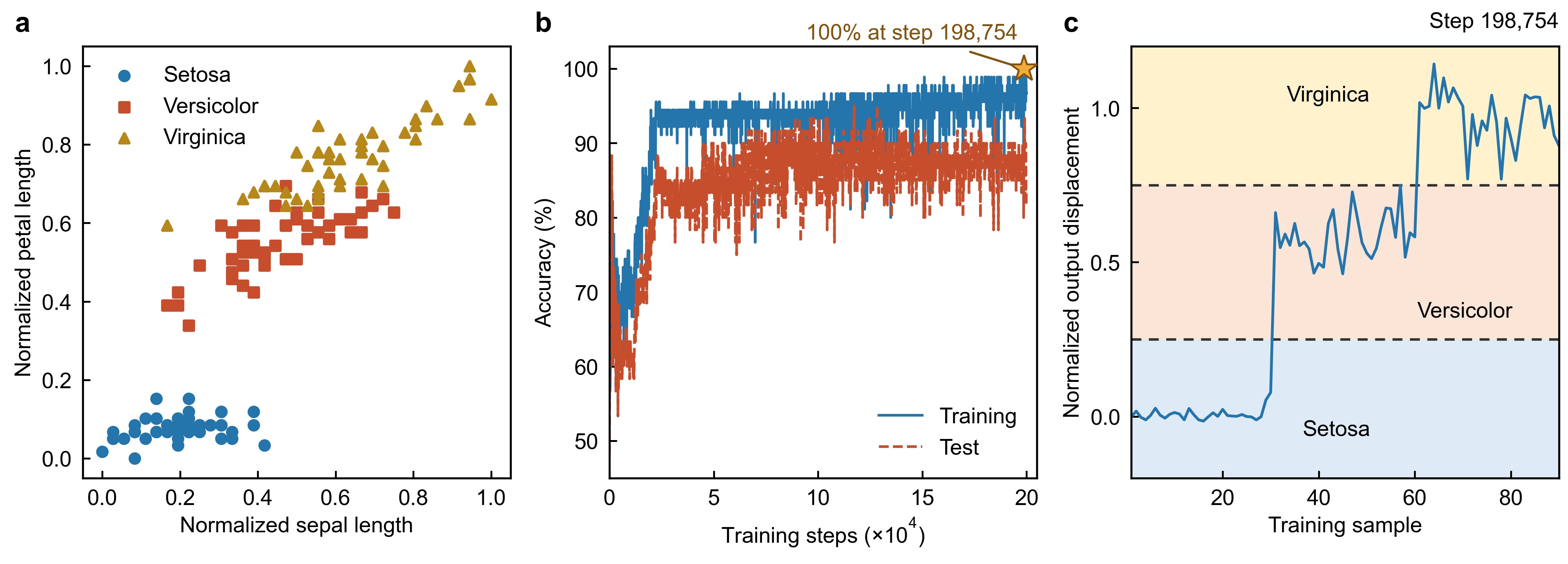}
    \caption{\textbf{Classification of three Iris species.}
    (\textbf{a}) Normalized sepal length and petal length for the 150 samples. Colors and symbols indicate species.
    (\textbf{b}) Training accuracy (blue line) and test accuracy (orange line), plotted every 100 loading attempts. The star marks step 198,754, the first step at which all 90 training samples were classified correctly. At this step, 55 of the 60 test samples were classified correctly ($91.7\%$).
    (\textbf{c}) Normalized output displacement for each training sample at step 198,754. Samples are grouped by species in the same order as the target displacements, $0$, $0.5$, and $1$. Shaded bands indicate the accepted output ranges, and dashed lines mark the boundaries at $0.25$ and $0.75$.}
    \label{fig:ed2}
    \addcontentsline{toc}{subsubsection}{Extended Data Fig. 2}
\end{figure}

We demonstrated three-class classification on the Iris dataset, achieving 100\% training accuracy and 91.7\% test accuracy (Extended Data Fig.~\ref{fig:ed2}).

\Needspace{.72\textheight}

\begin{figure}[H]
    \capstart
    \centering
    \includegraphics[width=\linewidth]{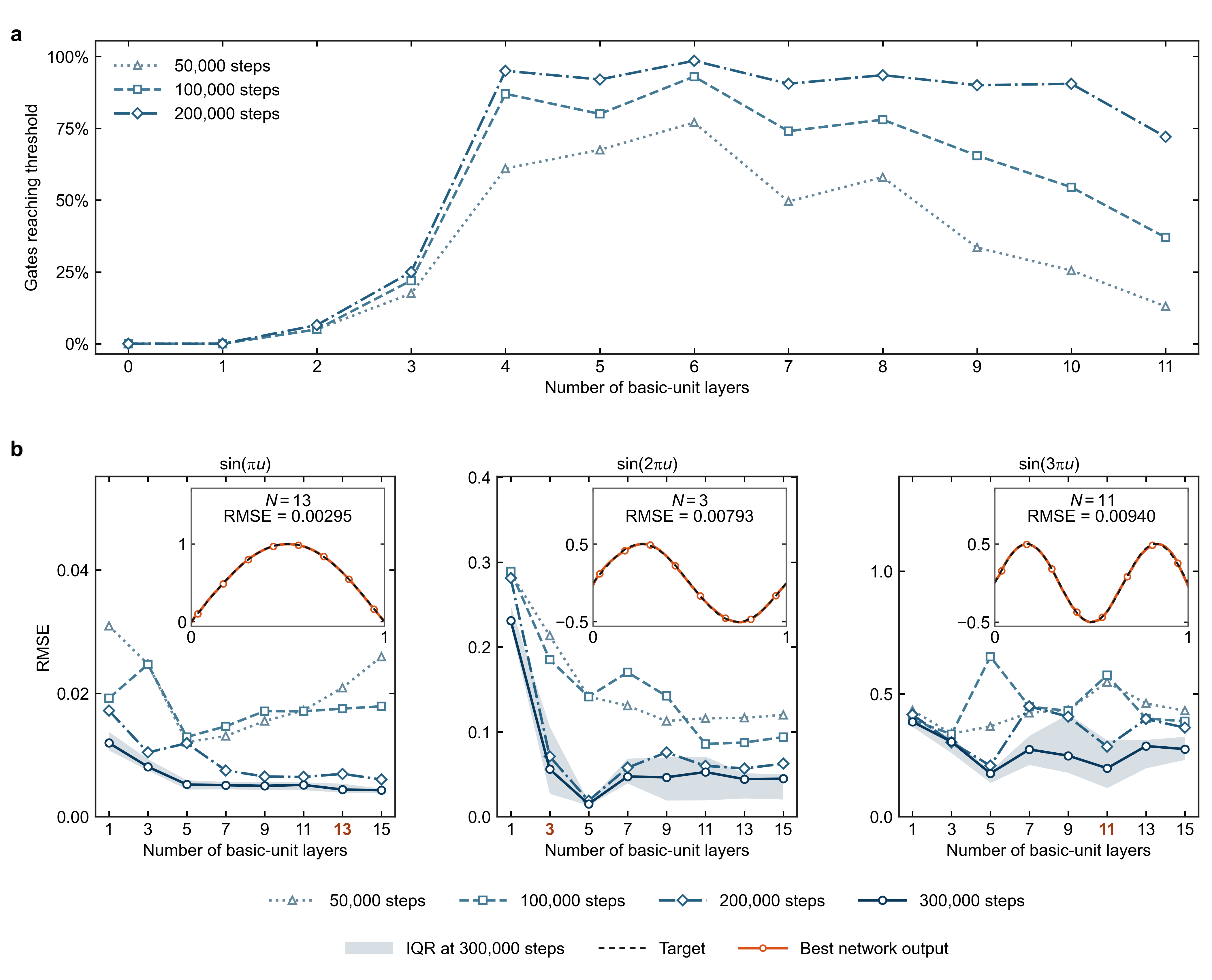}
    \caption{\textbf{Network depth and learning under a finite loading budget.}
    (\textbf{a}) Fraction of the same 200 two-input and four-output Boolean mappings that reached the learning threshold by 50,000, 100,000, or 200,000 loading attempts, shown for networks of 0--11 layers.
    (\textbf{b}) Median normalized root-mean-square error across 20 runs for each of three sinusoidal targets, evaluated at 50,000, 100,000, 200,000, and 300,000 loading attempts. Shading indicates the interquartile range at 300,000 attempts. Each inset compares the target (black dashed line) with the best individual fit across all depths, seeds, and loading steps (orange line). The orange tick on the horizontal axis marks the depth of that fit.}
    \label{fig:ed3}
    \addcontentsline{toc}{subsubsection}{Extended Data Fig. 3}
\end{figure}

We next asked whether adding layers improved network performance (Extended Data Fig.~\ref{fig:ed3}). Within the available training budgets, networks of intermediate depth generally performed best. Additional layers provide more degrees of freedom but increase the number of link lengths to be learned. This trade-off is relevant to in situ programming, where physical loading steps are limited.

\section*{Discussion}
\addcontentsline{toc}{section}{Discussion}

Our experiments with 3D-printed linkage–hinge networks demonstrate how IEP encodes task error directly as mechanical loading, allowing deformation itself to become the parameter update without external computation or storage of the individual link updates. Under the small-deformation assumption and for equal link stiffnesses, IEP is mathematically equivalent to gradient descent. This equivalence reveals how internal forces transmit error gradients through the network, leading to the uniform-force design principle that mitigates exploding and vanishing gradients. While force transmission governs trainability, network architecture determines expressive capacity.

In our prototypes, solenoids lock the adjustable links at their new lengths. An alternative could exploit the residual strain that polypropylene retains after unloading~\cite{drozdov2013residual}. This property could enable miniaturized, monolithic mechanisms that retain length changes without separate locks. Such implementations would be particularly advantageous for microscale robots and embedded structures, where space is limited and in situ learning could compensate for fabrication imperfections. Beyond linkage–hinge networks, extending IEP to origami structures \cite{wang2024reconfigurable}, kirigami sheets \cite{rafsanjani2018kirigami} or multistable mechanisms \cite{ai2024easy} could pave the way for a new class of adaptive metamaterial robots \cite{zheng2025metamaterial}.

More broadly, mechanical self-learning suggests a shift in robot design, from adding intelligence to fixed bodies toward making physical structures active participants in learning and adaptation.

\section*{Methods}
\addcontentsline{toc}{section}{Methods}

\subsection*{Experimental setup}
\label{sec:setup}
\addcontentsline{toc}{subsection}{Experimental setup}
The entire linkage–hinge network was designed in Autodesk Fusion and exported as STL files for 3D printing. The elastic element and sleeve of each adjustable link were fabricated from polylactic acid (PLA) using fused deposition modeling on an Ultimaker S3 printer. The solenoid (EBE Group TDS-03A) was mounted onto the sleeve using M2 screws. All links were then connected using ball bearings (123-3D.nl DME00082) to form the complete mechanism.

The boundary conditions of the mechanism in the experiment follow those illustrated in Fig.~\ref{fig:fig1}a. The horizontal displacements of the two left nodes serve as inputs A and B, while the horizontal displacement of the upper-right node defines output C. The vertical displacements of these three nodes and the lower-right support are constrained by linear rails (MGN12C). The initial lengths of links \(l_1\) to \(l_6\) in the experimental mechanism are 142~mm, 160~mm, 95~mm, 202~mm, 250~mm and 120~mm, respectively. The vertical spacings between the linear rails are \(d_1=60\)~mm, \(d_2=23\)~mm and \(d_3=92\)~mm (Fig.~\ref{fig:fig1}d).

During self-learning, the linkage–hinge network operates in two phases. In the forward phase, the stepper actuators (Actuonix S20-100-38-B) provide the prescribed input displacements to drive the mechanism. The solenoids remain unpowered, keeping the threaded rods engaged and locking the elastic elements in position relative to the sleeves, thereby fixing the five adjustable links at their current stress-free lengths. In this state, the mechanism retains two degrees of freedom. We treat the elastic deformation induced by friction during free motion as negligible compared with the prescribed input displacements. Under this approximation, the motion is governed by kinematic constraints and the output configuration is uniquely determined by geometric compatibility.

In each loading cycle of the automated experiments (Fig.~\ref{fig:fig1}g,h), the four input combinations of A and B are applied successively in the order \((1,1)\), \((0,1)\), \((1,0)\) and \((0,0)\), corresponding to columns (1)–(4) in Fig.~\ref{fig:fig1}f. The output is determined by the position of the right edge of the slider attached to the output node (Fig.~\ref{fig:fig1}e). Three black bands of nominal width \(0.25\Delta_{\mathrm{in}}\) (5~mm) divide the output direction into two effective regions, each of nominal width \(0.75\Delta_{\mathrm{in}}\) (15~mm). When the right edge of the slider (marked by a red dashed line) falls within the left region, the output is classified as 0. When it falls within the right region, the output is classified as 1.

In the backward phase, the input nodes are held fixed, rendering the structure isostatic. In Supplementary Video~\hyperref[sv:1]{1}, the output node is manually displaced toward its target position. In the automated experiments, an external camera tracks the output node to measure the real-time deviation from the target. If the slider edge falls outside the target region, another stepper actuator displaces the output node by \(0.3\Delta_{\mathrm{in}}\) (6~mm) toward the desired state using camera feedback, inducing elastic deformation throughout the network. With the output node held in its loaded position, the solenoids are momentarily energized to release the threaded rods. The stored elastic strain then partially relaxes before the solenoids are switched off again, re-locking the elements at their updated stress-free lengths (see \hyperref[sec:assembly]{Assembly of the adjustable link}). The automated experiments were coordinated through Python scripts that handled video acquisition, solenoid switching and stepper motor control.

To calculate the errors in Fig.~\ref{fig:fig1}g,h, we measured the horizontal position of the lower-right corner of the output slider for each settled input. We normalized these positions using the 0 and 20~mm marks (both sides of the yellow reference area) in the first frame. Because we selected the reference nodes by clicking on the image during experimental calibration, each recording could have a positional offset. We therefore applied a single post hoc shift to all cycles of each recording. Using the final cycle, we chose the shift so that the midpoint between the largest output with target 0 and the smallest output with target 1 was 0.5. The errors in Fig.~\ref{fig:fig1}g and h thus incorporate this offset correction.

\subsection*{Assembly of the adjustable link}
\label{sec:assembly}
\addcontentsline{toc}{subsection}{Assembly of the adjustable link}

Supplementary Fig.~\ref{figS1}a shows the assembled adjustable link, and Supplementary Fig.~\ref{figS1}b shows its components in an exploded view. The sleeve and the elastic element were 3D-printed from polylactic acid (PLA). The shaft of the elastic element fits inside the sleeve, while its thin-walled elliptical segment provides axial compliance. A long threaded rod is fixed in slot 1 of the elastic element. A short threaded rod is fixed in slot 2 of the slider. The solenoid is mounted on the sleeve, and its actuator rod drives the slider.

When the solenoid is unpowered, the threads of the short rod engage those of the long rod, locking the axial position of the elastic element relative to the sleeve. The elliptical segment can still deform under load while the rods are engaged. During a learning step, the output is held in its loaded position, and the solenoid is briefly energized. The actuator rod retracts the slider, disengaging the threads and allowing the elastic element to slide axially within the sleeve as its stored elastic strain partially relaxes. When power is removed, the threads re-engage and fix the link at its updated rest length. The 0.5~mm thread pitch sets the nominal spacing between adjacent locking positions.

This design enables reliable switching between locked and unlocked states, providing a controllable physical mechanism for updating link lengths during the self-learning process.

\subsection*{Derivation of isostatic equilibrium propagation}
\label{sec:derivation}
\addcontentsline{toc}{subsection}{Derivation of isostatic equilibrium propagation}

For a prescribed input, we show that a small output load proportional to the negative output loss gradient induces a descent direction in link-length space, which coincides with the negative gradient when the adjustable links have equal axial stiffness. To formalize this connection, we derive the link-length update prescribed by gradient descent, denoted $\Delta \mathbf{l}_{\mathrm{GD}}$, and compare it with the deformation-induced update generated by IEP, denoted $\Delta \mathbf{l}_{\mathrm{IEP}}$.

Consider a mechanism composed of links connected by hinges. Let the total number of degrees of freedom be $n$, which is divided into three groups: input DOFs, hidden DOFs, and output DOFs, with respective sizes $n_{\mathrm{I}}$, $n_{\mathrm{H}}$, and $n_{\mathrm{O}}$. The corresponding node positions are denoted as $\mathbf{x}_{\mathrm{I}}$, $\mathbf{x}_{\mathrm{H}}$, and $\mathbf{x}_{\mathrm{O}}$. The training objective is represented by a loss function $\mathcal{L}$, which is typically a function of the output node positions $\mathbf{x}_{\mathrm{O}}$. If the link lengths are updated via gradient descent, the increment in link length $\mathbf{l}$ is given with the chain rule:
\begin{equation}
    \Delta \mathbf{l}_{\mathrm{GD}}
    = -\alpha\left(\frac{\partial \mathbf{x}_{\mathrm{O}}}{\partial \mathbf{l}}\right)^\top
    \frac{\partial \mathcal{L}}{\partial \mathbf{x}_{\mathrm{O}}}
    \label{eq:1}
\end{equation}
where $\alpha$ is the learning rate. The term $\partial \mathcal{L} / \partial \mathbf{x}_{\mathrm{O}}$ follows directly from the definition of loss. The key step is to determine $\partial \mathbf{x}_{\mathrm{O}} / \partial \mathbf{l}$, which requires analyzing the geometric relations of the network.

In a general linkage system, the change in link lengths $\Delta{\mathbf{l}}$ and the change in node positions $\Delta{\mathbf{x}}$ satisfy the compatibility relation $\Delta{\mathbf{l}} = \mathbf{B}\Delta{\mathbf{x}}$, where $\mathbf{B} \in \mathbb{R}^{m \times n}$ is the compatibility matrix~\cite{pellegrino1986matrix} of the linkage mechanism and $m$ is the number of links. The $e$-th row of $\mathbf{B}$ has the form
\(\mathbf{B}_e = \bigl[0,\ldots,\allowbreak ({\mathbf{x}_i - \mathbf{x}_j})^T/{\lVert \mathbf{x}_i - \mathbf{x}_j\rVert},\ldots,\allowbreak -({\mathbf{x}_i - \mathbf{x}_j})^T/{\lVert \mathbf{x}_i - \mathbf{x}_j\rVert},\ldots, 0\bigr]\)
where nodes $i$ and $j$ are the endpoints of link $e$. Based on the DOF partition, the compatibility matrix can be divided into blocks as $\mathbf{B}=\left[\mathbf{B}_{\mathrm{I}}, \mathbf{B}_{\mathrm{H}}, \mathbf{B}_{\mathrm{O}}\right]$, so that $\Delta \mathbf{l} = \mathbf{B}_{\mathrm{I}} \Delta \mathbf{x}_{\mathrm{I}} + \mathbf{B}_{\mathrm{H}} \Delta \mathbf{x}_{\mathrm{H}} + \mathbf{B}_{\mathrm{O}} \Delta \mathbf{x}_{\mathrm{O}}$. Since input-node positions are prescribed during training, we set $\Delta \mathbf{x}_{\mathrm{I}}=0$, which yields $\Delta \mathbf{l} = \mathbf{B}_{\mathrm{H}} \Delta \mathbf{x}_{\mathrm{H}} + \mathbf{B}_{\mathrm{O}} \Delta \mathbf{x}_{\mathrm{O}}$. Define the combined displacement vector and the block compatibility matrix $\Delta \mathbf{x}_{\mathrm{HO}} =
(\Delta \mathbf{x}_{\mathrm{H}}^\top, \Delta \mathbf{x}_{\mathrm{O}}^\top)^\top$, $\mathbf{B}_{\mathrm{HO}}=\left[ \mathbf{B}_{\mathrm{H}},\mathbf{B}_{\mathrm{O}} \right]$, so that $\Delta \mathbf{l} = \mathbf{B}_{\mathrm{HO}} \Delta \mathbf{x}_{\mathrm{HO}}$. With the inputs held fixed, the independent link-length constraints match the remaining degrees of freedom. At a nonsingular isostatic configuration, \(\mathbf B_{\mathrm{HO}}\) is therefore square and invertible. Hence, $\Delta \mathbf{x}_{\mathrm{HO}} = \mathbf{B}_{\mathrm{HO}}^{-1} \Delta \mathbf{l}$. Using the projection matrix $\mathbf{P}_{\mathrm{O}}$ to extract the components corresponding to the output DOFs, we obtain $\Delta \mathbf{x}_{\mathrm{O}}= \mathbf{P}_{\mathrm{O}} \Delta \mathbf{x}_{\mathrm{HO}}= \mathbf{P}_{\mathrm{O}} \mathbf{B}_{\mathrm{HO}}^{-1} \Delta \mathbf{l}$. Hence, the sensitivity of the output positions to the change in link-length is ${\partial \mathbf{x}_{\mathrm{O}}}/{\partial \mathbf{l}} = \mathbf{P}_{\mathrm{O}} \mathbf{B}_{\mathrm{HO}}^{-1}$. Then, with equation~\eqref{eq:1}, the increment of link length in the gradient descent method is:
\begin{equation}
    \Delta \mathbf{l}_{\mathrm{GD}}
    = -\alpha \mathbf{B}_{\mathrm{HO}}^{-\top} \, \mathbf{P}_{\mathrm{O}}^{\top} \,
    \frac{\partial \mathcal{L}}{\partial \mathbf{x}_{\mathrm{O}}}
    \label{eq:2}
\end{equation}

During the backward loading phase, the inputs are held fixed and an external force $\mathbf F_{\mathrm O}$ is applied only at the output nodes. In the small-deformation regime, force balance on the hidden and output degrees of freedom gives
$
\mathbf K_{(\mathrm{HO,HO})}\,\Delta\mathbf x_{\mathrm{HO}}
=\mathbf P_{\mathrm O}^{\top}\mathbf F_{\mathrm O},
\mathbf K_{(\mathrm{HO,HO})}
=\mathbf B_{\mathrm{HO}}^{\top}
 \mathbf K_{\mathrm{diag}}
 \mathbf B_{\mathrm{HO}},
$
where $\mathbf K_{\mathrm{diag}}$ is the diagonal matrix of positive axial stiffnesses of the deformable links. The vector $\mathbf P_{\mathrm O}^{\top}\mathbf F_{\mathrm O}$ has zero entries on the hidden degrees of freedom. At a nonsingular isostatic configuration, the reduced compatibility matrix $\mathbf B_{\mathrm{HO}}$ is square and invertible. Denoting the inverse of $\mathbf K_{(\mathrm{HO,HO})}$ by $\mathbf S_{(\mathrm{HO,HO})}$ and using $\Delta\mathbf l=\mathbf B_{\mathrm{HO}}\Delta\mathbf x_{\mathrm{HO}}$, we obtain
\begin{equation}
\begin{aligned}
\Delta\mathbf l_{\mathrm{IEP}}
&=\mathbf B_{\mathrm{HO}}\mathbf S_{(\mathrm{HO,HO})}
  \mathbf P_{\mathrm O}^{\top}\mathbf F_{\mathrm O}
  =\mathbf K_{\mathrm{diag}}^{-1}\mathbf B_{\mathrm{HO}}^{-\top}
  \mathbf P_{\mathrm O}^{\top}\mathbf F_{\mathrm O}.
\end{aligned}
\label{eq:3}
\end{equation}

The same operator $\mathbf B_{\mathrm{HO}}^{-\top}\mathbf P_{\mathrm O}^{\top}$ appears in the gradient-descent update in equation~\eqref{eq:2}. Applying an output force proportional to the negative loss gradient therefore produces a compliance-weighted gradient-descent update in link-length space. If $k_i$ is the axial stiffness of link $i$ and $k_0>0$ is a reference stiffness, each link's gradient-descent increment is scaled by $k_0/k_i$. For links of equal stiffness $k$, choosing $k_0=k$ recovers the ordinary gradient-descent update. The general force-loading rule and the resulting deformation are
\begin{equation}
\mathbf F_{\mathrm O}=-\alpha k_0
\frac{\partial\mathcal L}{\partial\mathbf x_{\mathrm O}},
\qquad
\Delta\mathbf l_{\mathrm{IEP}}
=k_0\mathbf K_{\mathrm{diag}}^{-1}\Delta\mathbf l_{\mathrm{GD}}.
\label{eq:4}
\end{equation}

Applying this force at the output nodes produces a compliance-weighted gradient-descent update in the link lengths. Differences in axial stiffness change the relative magnitudes of the link deformations, but the resulting update remains a descent direction. For positive axial stiffnesses and a nonzero loss gradient, the first-order change in the loss satisfies
\begin{equation}
\left(\frac{\partial\mathcal L}{\partial\mathbf l}\right)^{\top}
\Delta\mathbf l_{\mathrm{IEP}}
=
-\alpha k_0
\left(\frac{\partial\mathcal L}{\partial\mathbf l}\right)^{\top}
\mathbf K_{\mathrm{diag}}^{-1}
\frac{\partial\mathcal L}{\partial\mathbf l}
<0.
\label{eq:5}
\end{equation}
Thus, for the prescribed input, a sufficiently small update of the rest lengths along the induced deformation reduces the loss.

With the inputs held fixed, an output force $\mathbf F_{\mathrm O}$ produces an output displacement $\Delta\mathbf x_{\mathrm O}=\mathbf S_{\mathrm{OO}}\mathbf F_{\mathrm O}$, where $\mathbf S_{\mathrm{OO}}=\mathbf P_{\mathrm O}\mathbf S_{(\mathrm{HO,HO})}\mathbf P_{\mathrm O}^{\top}$ is the output compliance evaluated at the pre-load configuration. Substituting the force-loading rule from equation~\eqref{eq:4} gives
$\Delta\mathbf x_{\mathrm O}=-\alpha k_0\,\mathbf S_{\mathrm{OO}}
    \frac{\partial\mathcal L}{\partial\mathbf x_{\mathrm O}}.$
Within the small-deformation regime, prescribing this displacement at the output nodes produces the same equilibrium configuration as applying the force in equation~\eqref{eq:4}. Both loading protocols therefore induce the same compliance-weighted link deformation,
$\Delta\mathbf l_{\mathrm{IEP}}=k_0\mathbf K_{\mathrm{diag}}^{-1}\Delta\mathbf l_{\mathrm{GD}}$.

When all adjustable links have the same axial stiffness $k$, choosing $k_0=k$ gives $\mathbf K_{\mathrm{diag}}=k\mathbf I$ and hence $\Delta\mathbf l_{\mathrm{IEP}}=\Delta\mathbf l_{\mathrm{GD}}$. The corresponding force and displacement loads~are
\begin{equation}
    \mathbf F_{\mathrm O}
    =-\alpha k\frac{\partial\mathcal L}{\partial\mathbf x_{\mathrm O}},
    \qquad
    \Delta\mathbf x_{\mathrm O}
    =-\alpha k\,\mathbf S_{\mathrm{OO}}
    \frac{\partial\mathcal L}{\partial\mathbf x_{\mathrm O}}.
    \label{eq:6}
\end{equation}
For any set of positive link stiffnesses, the force in equation~\eqref{eq:4} can be prescribed directly from the loss gradient at the output. Equal stiffness gives the additional benefit that the relative deformations of the links reproduce the relative components of the ordinary negative gradient. Mechanical equilibrium determines these individual deformations without requiring the controller to reconstruct the internal geometry.

A particularly simple displacement-loading rule follows when the loss is the local elastic energy required to move the output from its current position $\mathbf x_{\mathrm O}$ to the target $\mathbf x_{\mathrm O}^{t}$. In the linearized response about the pre-load configuration, this energy is
$\mathcal L_E
    =\frac{1}{2}
    (\mathbf x_{\mathrm O}-\mathbf x_{\mathrm O}^{t})^{\top}
    \mathbf S_{\mathrm{OO}}^{-1}
    (\mathbf x_{\mathrm O}-\mathbf x_{\mathrm O}^{t}).$
For a positive-definite output compliance, this energy is a positive quadratic measure of the output mismatch and vanishes at the target.

Holding the output compliance $\mathbf S_{\mathrm{OO}}$ fixed for the current loading step gives
$\partial\mathcal L_E/\partial\mathbf x_{\mathrm O}
=\mathbf S_{\mathrm{OO}}^{-1}(\mathbf x_{\mathrm O}-\mathbf x_{\mathrm O}^{t})$.
Substituting this gradient into the displacement-loading equation cancels the output compliance and yields
\begin{equation}
    \Delta\mathbf x_{\mathrm O}
    =\alpha k_0(\mathbf x_{\mathrm O}^{t}-\mathbf x_{\mathrm O}).
    \label{eq:7}
\end{equation}
Thus, the actuator can prescribe the displacement directly from the measured output mismatch, even as the compliance changes from one configuration to the next. For unequal link stiffnesses, this displacement induces a compliance-weighted descent direction. For equal stiffnesses and $k_0=k$, equation~\eqref{eq:7} reduces to equation~\eqref{eq:output-displacement} in the main text and induces the ordinary gradient-descent direction.

\subsection*{Numerical simulation of isostatic equilibrium propagation}
\label{sec:simulation}
\addcontentsline{toc}{subsection}{Numerical simulation of isostatic equilibrium propagation}

We simulated isostatic equilibrium propagation (IEP) by repeating three operations: computing the unloaded configuration for a prescribed input, solving for the elastic deformation under displacement loading, and updating the rest lengths of the adjustable links. We used this procedure for the network training in Figs.~\ref{fig:fig3} and~\ref{fig:fig4} and for the supplementary learning tasks. The six-link comparison in Fig.~\ref{fig:fig2}a,b used the modified update described below. Figure~\ref{fig:fig2}c,d compares experimental measurements with the predicted descent direction.

For each training input, we first computed the unloaded configuration with the links held at their current rest lengths. The nodes satisfied the link-length and guide-rail constraints on the assembly branch determined by the initial geometry. The position of the output slider in this configuration gave the response before loading. In the network simulations, when the requested input was unreachable, we used bisection along the segment joining a known reachable input to the requested input. We started the loading calculation from the reachable side of this boundary. In that case, the prescribed displacement could include both an input correction toward the requested input and an output displacement toward the target.

During loading, we modeled the adjustable links as axially elastic bars connected by ideal hinges. For a bar $e$ joining nodes $i$ and $j$, the axial force was
$N_e = k_e\bigl(\ell_e-\ell_e^0\bigr),\ell_e = \|\mathbf{x}_j-\mathbf{x}_i\|$,
where $k_e$ is the axial stiffness and $\ell_e^0$ is the bar length in the unloaded configuration immediately before that loading attempt. With the prescribed displacements held fixed, we solved for force balance in the remaining degrees of freedom. For an inclined guide rail, the slider had one free displacement along the rail and force balance was enforced in that direction.

For the network calculations in Fig.~\ref{fig:fig3} and Fig.~\ref{fig:fig4}c-e, we assembled the analytical tangent stiffness of the bars and solved the nonlinear equilibrium equations with a sparse Newton method. We used unilateral angular stops to keep the linkage on its reference assembly branch. When a stop became active, its reaction was included in the equilibrium equations. The angular margin compared with a collinear configuration was $3^\circ$ for Fig.~\ref{fig:fig3} and Fig.~\ref{fig:fig4}c, d and $0.1^\circ$ for the spiral and Iris classification tasks. At each Newton iteration, we first tested trial steps for a decrease in the equilibrium residual. If the full step and five successive halvings failed this test and no stop was active, a trial step along the Newton direction could be accepted on the basis of sufficient decrease in elastic energy. Convergence required a maximum absolute force residual of $10^{-12}$ in the free degrees of freedom and satisfaction of the angular constraints. For the alternative five-link unit in Supplementary Fig.~\ref{figS3} (Supplementary Note~\hyperref[sn:2]{2}), we checked the local $3^\circ$ angular margin after solving for equilibrium.

After an accepted loading attempt, we set the rest length of each adjustable bar to the distance between its end nodes in the loaded configuration. These updated lengths determined the unloaded response to the next input. If we failed to find a feasible equilibrium configuration, we retained the previous rest lengths. The input sampling, prescribed output increments, and scoring rules for curve fitting and classification are given in Supplementary Notes~\hyperref[sn:3]{3}, \hyperref[sn:4]{4} and~\hyperref[sn:5]{5}.

For the comparison in Fig.~\ref{fig:fig2}a,b, we used the six-bar mechanism in Fig.~\ref{fig:fig1}a. Five links (\(L_1\)–\(L_5\)) had equal axial stiffness and adjustable rest lengths. The output link \(L_6\) remained rigid. We enforced the length of the rigid link during loading with a Lagrange multiplier and solved the resulting equilibrium and constraint equations by damped Newton iteration.

For the theoretical trajectory, we calculated the descent direction of the local elastic-energy loss
\(\mathcal L_E = \frac{1}{2} (\mathbf x_{\mathrm O}^{t}-\mathbf x_{\mathrm O})^\top \mathbf S_{\mathrm{OO}}^{-1} (\mathbf x_{\mathrm O}^{t}-\mathbf x_{\mathrm O})\)
from the linearized kinematics, using the output compliance of the current pre-load configuration. For the three IEP trajectories, we displaced the output toward its target by \(0.02\), \(0.10\) or \(0.50\,\Delta_{\mathrm{in}}\), solved for nonlinear equilibrium and used the resulting changes in the five adjustable link lengths as the update direction. All four trajectories started from the same geometry and followed the same random sequence of input pairs. To compare the directions at a common step size, we rescaled both the theoretical descent vector and each five-link deformation vector to a Euclidean norm of \(2\times10^{-4}\) in model length units before updating the rest lengths.

For the AND operation, input displacements of 0 and \(\Delta_{\mathrm{in}}=0.1\) represented binary 0 and 1, respectively. The target for binary 0 was the output position of the initial mechanism at input \((0,0)\). The target for binary 1 was one input stroke, \(\Delta_{\mathrm{in}}\), farther along the output rail. At each training step, we evaluated the normalized error over all four input pairs,
\(E=\frac{1}{2\Delta_{\mathrm{in}}^2} \sum_{i=1}^{4} \left\lVert \mathbf x_{\mathrm O}^{(i)} -\mathbf x_{\mathrm O}^{t,(i)} \right\rVert^2\),
where \(\mathbf x_{\mathrm O}^{(i)}\) and \(\mathbf x_{\mathrm O}^{t,(i)}\) are the actual and target output positions for input pair \(i\). This error differs from the experimental error in Fig.~\ref{fig:fig1}g,h, which incorporates a penalty for outputs outside their target regions. Training stopped when \(E\leq0.008\), with a maximum of 20,000 updates.

For the comparison in Fig.~\ref{fig:fig2}b, we evaluated all three loading amplitudes at the same sequence of configurations. Before each update along the theoretical trajectory, we imposed the selected input and calculated the predicted descent direction. Starting from that same configuration each time, we independently applied each of the three output displacements and computed the signed cosine similarity between the resulting five-link deformation vector and the predicted descent direction.

For the mechanism networks in Fig.~\ref{fig:fig3}c,d, we trained single-layer and 27-layer networks to perform the AND operation at guide-rail angles of \(0^\circ\), \(+7^\circ\) and \(-7^\circ\). The same random sequence of input combinations was used for the three angles at each network depth. Input displacements of 0 and \(\Delta_{\mathrm{in}}=0.1\) represented binary 0 and 1, respectively.

In each training step, we randomly selected one of the four input combinations and displaced the output node toward its target by the smaller of \(0.02\Delta_{\mathrm{in}}\) and the remaining distance to the target. We then used the resulting elastic deformations to update the stress-free lengths of the links. The normalized training error was evaluated over all four input combinations using the same definition as in Fig.~\ref{fig:fig2}a. For unreachable inputs, we evaluated the output at the reachable boundary. Training stopped when the normalized error fell below 0.008 or when the number of recorded configurations reached 10,000 for the single-layer network and 15,000 for the 27-layer network, including the initial configuration.

To characterize force transmission independently of the training trajectories, we performed a separate loading calculation for each guide-rail angle using the initial geometry of the 27-layer network (Fig.~\ref{fig:fig3}e). Both inputs were held at zero, and the output was displaced by \(0.02\Delta_{\mathrm{in}}\) toward the position corresponding to logic~1. For each link \(i\), we calculated the signed axial strain as \(\varepsilon_i=\Delta l_i/l_i^0\), where \(l_i^0\) is the initial stress-free length and \(\Delta l_i\) is the change in stress-free length induced by the loading step. We then calculated the arithmetic mean of the signed axial strains over the 16 links in each even-numbered layer from layer~2 to layer~26. The ratio of the mean strain in layer~2 to that in layer~26 was used to quantify the variation in strain between the input and output sides of the network.

For the binary logic network in Fig.~\ref{fig:fig4}a, we used an input preprocessing layer followed by three layers containing three, two and one learnable basic units, respectively. In a programmable logic array, both a signal and its negation are available to the logic gates, allowing AND and OR operations to be combined to construct arbitrary Boolean functions. We adopted the same principle in the mechanical architecture by supplying each input displacement in both its original and inverted forms. The mechanical inverter maps an input displacement \(x_{\mathrm I}\) to \(\Delta_{\mathrm{in}}-x_{\mathrm I}\). Thus, when both inputs advance by one stroke, the original and inverted signals move by one stroke in opposite directions. All guide rails in the subsequent learnable units permit horizontal motion, preserving the uniform-force design principle.

For the XOR operation in Fig.~\ref{fig:fig4}c, input displacements of 0 and \(\Delta_{\mathrm{in}}=0.1\) represented binary~0 and 1, respectively. The target output displacement was \(\Delta_{\mathrm{in}}\) when the two inputs differed and 0 when they were equal. In each training step, we randomly selected one of the four input combinations with equal probability and displaced the output toward its target by the smaller of \(0.02\Delta_{\mathrm{in}}\) and the remaining distance to the target. We then used the resulting elastic deformations to update the stress-free lengths of the adjustable links.

The normalized training error was evaluated over all four input combinations using the same definition as in Fig.~\ref{fig:fig2}a. For unreachable inputs, we evaluated the output at the reachable boundary. Training stopped when the normalized error fell below 0.008. The network reached a normalized error of 0.00779 after 576 loading attempts. With the trained link lengths fixed, we calculated the equilibrium configurations for all four input combinations. The corresponding output positions are shown in the insets of Fig.~\ref{fig:fig4}c.

For the continuous motion and classification tasks, we retained the same architectural principle of connecting learnable two-input units in layers, while varying the number of inputs and the arrangement of units to accommodate different target mappings. The network geometries, training procedures and evaluation methods for these tasks are described in Supplementary Notes~\hyperref[sn:3]{3}--\hyperref[sn:6]{6}. The reference software versions for the archived workflows are MATLAB R2024b (MathWorks) and Python 3.13.2.

\subsection*{Experimental measurement of link deformation}
\label{sec:fig2measurement}
\addcontentsline{toc}{subsection}{Experimental measurement of link deformation}

To quantify the agreement between the measured link deformation and the theoretical descent direction, we analyzed the four video recordings used in Fig.~\ref{fig:fig1}g. The positions of the six pivots were tracked in each recording and converted from pixel coordinates to physical coordinates using the experimental calibration. We identified loading events from sustained motion of the output node while both input nodes remained stationary.

For each loading event, we obtained the pre-load and held configurations from the median coordinates of the tracked pivots over the corresponding video frames. The length of each link was calculated as the Euclidean distance between its two end nodes. The measured deformation of link \(i\) was defined as
\(\Delta l_i^{\mathrm{exp}}=l_i^{\mathrm{held}}-l_i^{\mathrm{pre}}\),
where \(l_i^{\mathrm{pre}}\) and \(l_i^{\mathrm{held}}\) denote the link lengths immediately before loading and in the held configuration, respectively. The length changes of the five adjustable links formed the experimental deformation vector \(\Delta\mathbf l_{\mathrm{exp}}\).

We calculated the theoretical descent direction for each loading event using its measured pre-load geometry and the corresponding truth-table target. The initial configuration at input \((0,0)\) provided the reference positions of the input and output nodes. Input displacements exceeding 10~mm were classified as binary 1. The target output positions for binary 0 and 1 corresponded to displacements of 0 and 20~mm, respectively, relative to the initial output position. In the linearized calculation, the input nodes were held fixed, the five adjustable links were assigned equal axial stiffness and the output link \(L_6\) was constrained to remain rigid.

We compared the measured deformation vector \(\Delta\mathbf l_{\mathrm{exp}}\) with the theoretical descent direction \(\Delta\mathbf l_{\mathrm{GD}}\) using the signed cosine similarity
\(s=\nobreak(\Delta\mathbf l_{\mathrm{exp}}^\top\Delta\mathbf l_{\mathrm{GD}})/(\lVert\Delta\mathbf l_{\mathrm{exp}}\rVert\;\lVert\Delta\mathbf l_{\mathrm{GD}}\rVert)\).
A value of \(s=1\) indicates perfect directional agreement, whereas \(s=-1\) indicates opposite directions. Only the five adjustable links were included in the calculation. For the link-by-link comparison in Fig.~\ref{fig:fig2}d, both vectors were normalized to unit Euclidean norm. The measured length changes of all six links were retained in the corresponding photographic overlays.

\clearpage
\subsection*{Use of artificial intelligence}
\addcontentsline{toc}{subsection}{Use of artificial intelligence}
The authors used GPT-6 (OpenAI) to improve the English of the manuscript and Codex (OpenAI) to assist with code organization and verification. The authors alone conceived the study, conducted the research, wrote the original codes and interpreted the data. They reviewed all AI output and take full responsibility for the manuscript.

\section*{Data availability}
\addcontentsline{toc}{section}{Data availability}
The data supporting the findings of this study are available from the corresponding author upon reasonable request. We obtained the Iris dataset from the MATLAB Deep Learning Toolbox (MathWorks). The corresponding data are also available from the UCI Machine Learning Repository (Supplementary Note~\hyperref[sn:5]{5}).

\section*{Code availability}
\addcontentsline{toc}{section}{Code availability}
The MATLAB and Python codes used for numerical simulations, experimental data analysis and figure generation are available from the corresponding author upon reasonable request.

\section*{Acknowledgements}
\addcontentsline{toc}{section}{Acknowledgements}
We are grateful to Parisa Omidvar, Alice Louvet, Hinco Schoenmaker and Gino Hoft for their assistance and advice during the experiments.

\section*{Funding}
\addcontentsline{toc}{section}{Funding}
This research was funded in part by the Swiss National Science Foundation (SNSF) under grant no.~\href{https://data.snf.ch/grants/grant/10000756}{10000756}.

\section*{Author contributions}
\addcontentsline{toc}{section}{Author contributions}
T.M. and \mbox{M.S.-G.} conceived the study. T.M. developed the methodology and software, performed the experiments and numerical simulations, and analyzed the data. \mbox{M.S.-G.} supervised the research, provided resources and acquired funding. Both authors contributed to writing and revising the manuscript.

\section*{Competing interests}
\addcontentsline{toc}{section}{Competing interests}
The authors declare no competing interests.

\clearpage
\pdfbookmark[1]{References}{refs}
\AddToHookNext{env/thebibliography/begin}{\setlength{\bibsep}{8.5pt}\interlinepenalty=10000\relax}

\clearpage

\renewcommand{\figurename}{Supplementary Fig.}
\renewcommand{\thefigure}{\arabic{figure}}
\renewcommand{\thetable}{S\arabic{table}}
\renewcommand{\theequation}{S\arabic{equation}}
\renewcommand{\thepage}{S\arabic{page}}
\renewcommand{\theHfigure}{S\arabic{figure}}
\renewcommand{\theHtable}{S\arabic{table}}
\renewcommand{\theHequation}{S\arabic{equation}}
\setcounter{figure}{0}
\setcounter{table}{0}
\setcounter{equation}{0}
\setcounter{page}{1}

\pdfbookmark[0]{Supplementary Information}{supplement}
\begin{center}
{\Large\bfseries Supplementary Information for\\[6pt]
Physical learning in robotic mechanisms via isostatic equilibrium propagation\par}
\medskip
Tie~Mei,
Marc~Serra-Garcia$^{\ast}$\\
\small$^\ast$Corresponding author. Email: M.SerraGarcia@amolf.nl\\
\end{center}

\begin{figure}[p]
    \capstart
    \centering
    \includegraphics[width=\linewidth]{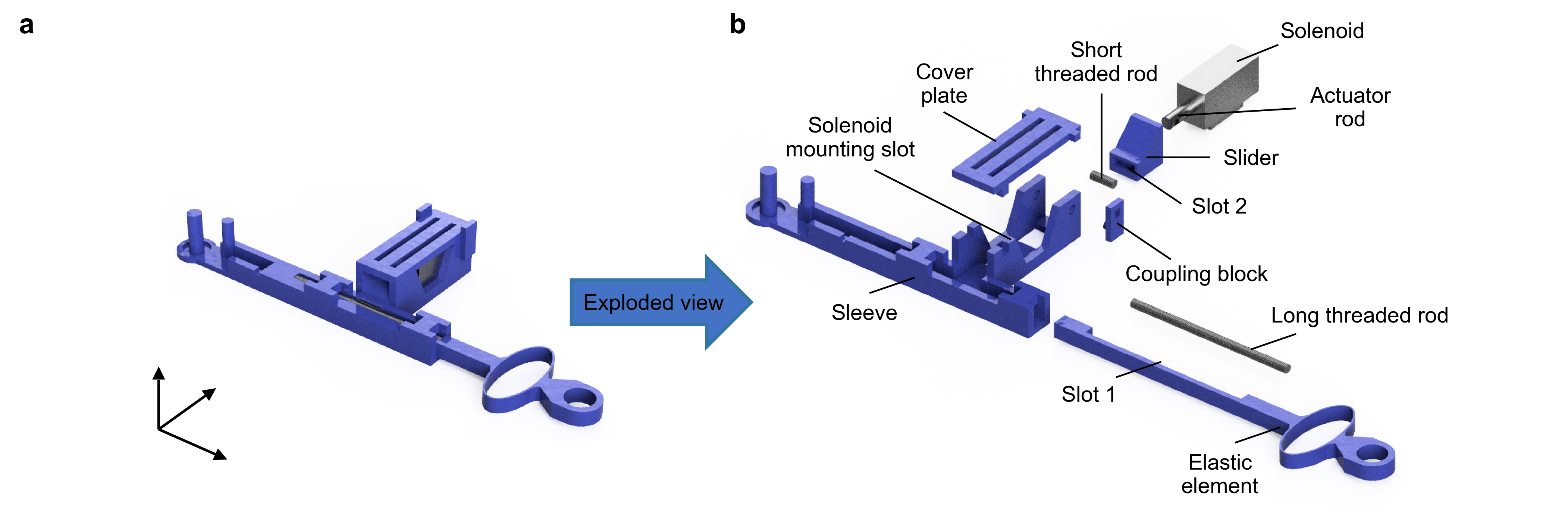}
    \caption{\textbf{Solenoid-actuated adjustable link.}
        (\textbf{a}) Assembled link.
        (\textbf{b}) Exploded view of the locking mechanism. The long threaded rod
        in slot~1 of the elastic element engages the short threaded rod in slot~2
        of the slider. Energizing the solenoid retracts the slider and releases
        the lock.}
    \label{figS1}
    \addcontentsline{toc}{section}{Supplementary Fig. 1}
\end{figure}

\pdfbookmark[1]{Contents}{suppcontents}
\begingroup
\hypersetup{linkcolor=black}
\setlength{\parindent}{0pt}
\small
\subsubsection*{Supplementary Figures}
\noindent\hangindent=1.65em\hangafter=1\hyperref[figS1]{\makebox[1.65em][l]{\textbf{1}}Solenoid-actuated adjustable link}\nobreak\dotfill\hyperref[figS1]{\pageref*{figS1}}\par\smallskip
\noindent\hangindent=1.65em\hangafter=1\hyperref[figS2]{\makebox[1.65em][l]{\textbf{2}}Design of the basic unit}\nobreak\dotfill\hyperref[figS2]{\pageref*{figS2}}\par\smallskip
\noindent\hangindent=1.65em\hangafter=1\hyperref[figS3]{\makebox[1.65em][l]{\textbf{3}}Logic learning in an alternative five-link unit}\nobreak\dotfill\hyperref[figS3]{\pageref*{figS3}}\par\smallskip
\subsubsection*{Supplementary Notes}
\noindent\hangindent=1.65em\hangafter=1\hyperref[sn:1]{\makebox[1.65em][l]{\textbf{1}}Design of the basic unit}\nobreak\dotfill\hyperref[sn:1]{\pageref*{sn:1}}\par\smallskip
\noindent\hangindent=1.65em\hangafter=1\hyperref[sn:2]{\makebox[1.65em][l]{\textbf{2}}Logic learning in an alternative five-link unit}\nobreak\dotfill\hyperref[sn:2]{\pageref*{sn:2}}\par\smallskip
\noindent\hangindent=1.65em\hangafter=1\hyperref[sn:3]{\makebox[1.65em][l]{\textbf{3}}Learning prescribed displacement curves}\nobreak\dotfill\hyperref[sn:3]{\pageref*{sn:3}}\par\smallskip
\noindent\hangindent=1.65em\hangafter=1\hyperref[sn:4]{\makebox[1.65em][l]{\textbf{4}}Classification of two intertwined spiral curves}\nobreak\dotfill\hyperref[sn:4]{\pageref*{sn:4}}\par\smallskip
\noindent\hangindent=1.65em\hangafter=1\hyperref[sn:5]{\makebox[1.65em][l]{\textbf{5}}Classification of Iris species}\nobreak\dotfill\hyperref[sn:5]{\pageref*{sn:5}}\par\smallskip
\noindent\hangindent=1.65em\hangafter=1\hyperref[sn:6]{\makebox[1.65em][l]{\textbf{6}}Effect of network depth on learning performance}\nobreak\dotfill\hyperref[sn:6]{\pageref*{sn:6}}\par\smallskip
\subsubsection*{Supplementary Video captions}
\noindent\hangindent=1.65em\hangafter=1\hyperref[sv:1]{\makebox[1.65em][l]{\textbf{1}}Self-learning in a linkage--hinge network by manual loading at the output node}\nobreak\dotfill\hyperref[sv:1]{\pageref*{sv:1}}\par\smallskip
\noindent\hangindent=1.65em\hangafter=1\hyperref[sv:2]{\makebox[1.65em][l]{\textbf{2}}Self-learning in a linkage--hinge network through automated loading at the output node}\nobreak\dotfill\hyperref[sv:2]{\pageref*{sv:2}}\par\smallskip
\noindent\hangindent=1.65em\hangafter=1\hyperref[sv:3]{\makebox[1.65em][l]{\textbf{3}}A single linkage--hinge network alternating between AND and OR}\nobreak\dotfill\hyperref[sv:3]{\pageref*{sv:3}}\par\smallskip
\medskip
\noindent Supplementary Videos~\hyperref[sv:1]{1}--\hyperref[sv:3]{3} are supplied as separate files.\par
\medskip
\noindent\hyperref[si:references]{\textbf{Supplementary References}}\nobreak\dotfill\hyperref[si:references]{\pageref*{si:references}}\par
\endgroup

\clearpage

\clearpage

\subsection*{Supplementary Notes}
\addcontentsline{toc}{section}{Supplementary Notes}

\subsubsection*{\fontsize{10bp}{12bp}\selectfont Supplementary Note 1 -- Design of the basic unit}\label{sn:1}
\addcontentsline{toc}{subsection}{Supplementary Note 1 -- Design of the basic unit}

In designing the basic unit, our objectives were threefold. First, we used displacements as both inputs and outputs and required each unit to have two inputs and one output. This is the simplest arrangement that allows a unit to combine two signals and allows larger input--output mappings to be constructed through modular composition. Second, the unit had to satisfy the uniform-force design principle when repeated in a network. We therefore chose parallel guides that only permit horizontal motion. Third, under these constraints, we sought a geometry that could learn the four binary logic relations compatible with the common translation of the inputs: AND ($C=AB$), OR ($C=A+B$), $C=A$, and $C=B$.

The design process combined structural reasoning with optimization of the geometric parameters. We first considered the simplest planar linkage that could couple two input sliders to one output slider. Constraining each of the three sliders to horizontal motion leaves three degrees of freedom (DOFs). A single link would reduce this number to two degrees of freedom, but could connect only two of the three sliders. Introducing an internal hinge gives four nodes and $2\times4-3=5$ DOFs before links are added. Three independent link constraints then leave the two DOFs required for the inputs. This gives the minimal three-link unit shown in Supplementary Fig.~\ref{figS2}a.

\begin{figure}[H]
    \capstart
    \centering
    \includegraphics[width=\linewidth]{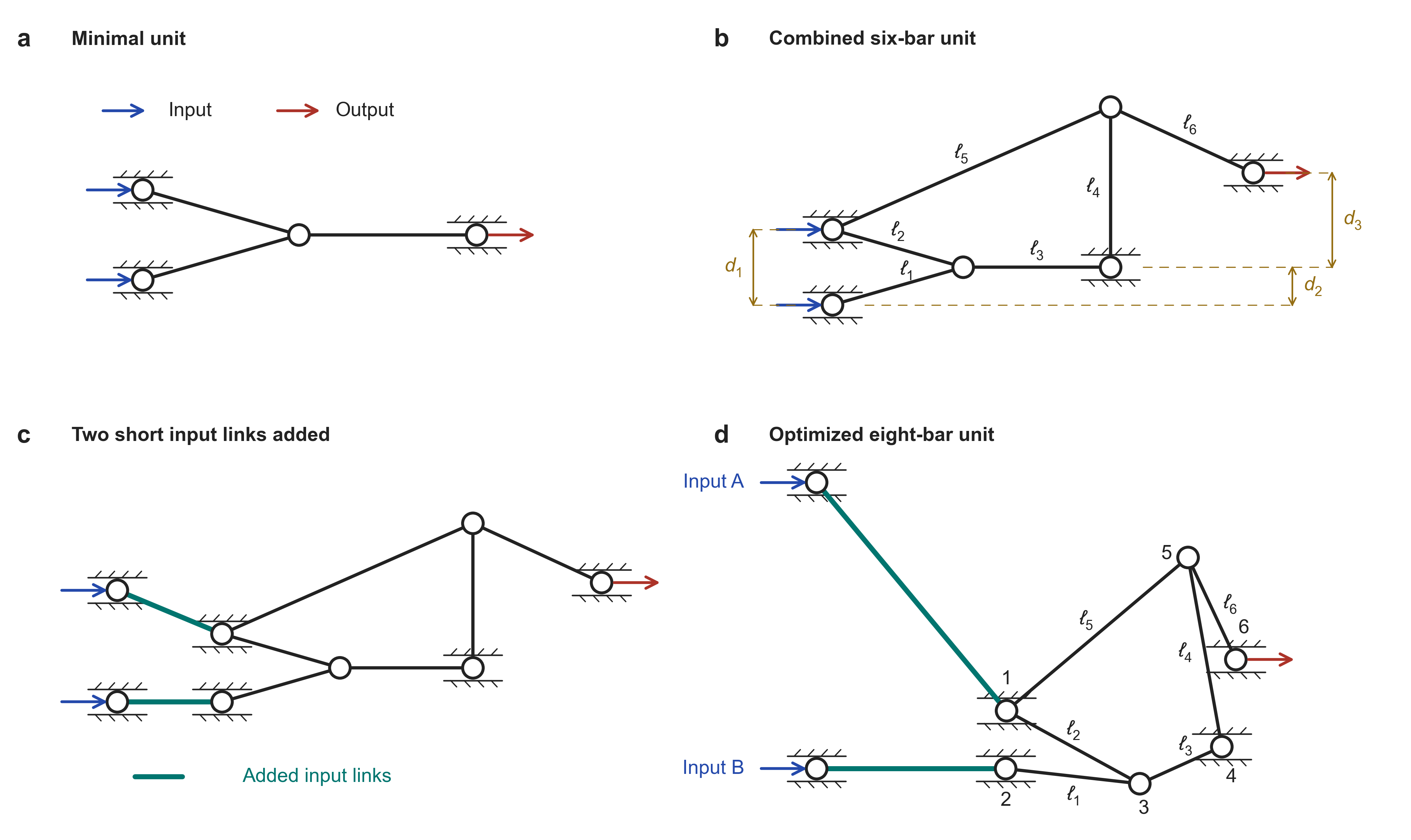}
    \caption{\textbf{Design of the basic unit.}
        (\textbf{a}) The minimal two-input, one-output structure.
        (\textbf{b}) Six-link core obtained by combining two minimal units.
        The core link lengths are denoted by $\ell_1$--$\ell_6$, and the rail
        spacings by $d_1$--$d_3$.
        (\textbf{c}) Two additional links (teal) connect the input sliders to the
        six-link core to provide clearance at the drive ends.
        (\textbf{d}) Optimized eight-link reference geometry used in the main text.
        }
    \label{figS2}
    \addcontentsline{toc}{subsubsection}{Supplementary Fig. 2}
\end{figure}

Combining two minimal units gives the six-link core in Supplementary Fig.~\ref{figS2}b, which provides the topology of the experimental mechanism in Fig.~\ref{fig:fig1}. Its six link lengths are denoted by $\ell_1$--$\ell_6$, and the three rail spacings by $d_1$--$d_3$. To provide clearance for the input drives when units are connected in a network, we added one link between each drive and the six-link core (Supplementary Fig.~\ref{figS2}c, teal). Supplementary Fig.~\ref{figS2}d shows the optimized eight-link reference geometry used in the network simulations of Fig.~\ref{fig:fig3}, with both inputs at zero and $\varphi=0^\circ$. The numbers 1--6 in panel d identify the nodes of the six-link core. The dimensions of the fabricated six-link mechanism are given in \hyperref[sec:setup]{Methods}.

To identify geometries that could learn all four logic gates, we started from a randomly selected eight-link configuration that admitted all four binary input pairs. The design variables were the eight link lengths and four independent rail heights. The lower input drive and its corresponding slider in the core mechanism were constrained at the same height to ensure that the connecting link remained horizontal. For each candidate geometry, we measured the output displacement relative to its position at input $(0,0)$ and normalized it by the input stroke $\Delta_{\mathrm{in}}$. For each gate, the loss was $E=\frac{1}{2}\sum_{i=1}^{4}(C_i-T_i)^2$ where $C_i$ is the normalized output and $T_i$ is the target binary output for the input pair $i$. We estimated the gradient by finite differences and updated the design parameters along the normalized descent direction. The initial step length was 0.001 in model units and was halved as needed to obtain a feasible geometry with a lower loss.

Following the idea of training a geometry on successive tasks~\cite{Falk2023Learning}, we presented the four gates once per block in random order, using the geometry obtained for one gate as the starting point for the next. To favor geometries that could adapt in fewer steps, we progressively reduced the maximum number of updates per gate from 128 to 64, 32, 16, and 8, with six training blocks at each budget. We assessed the initial geometry and the geometry obtained after each block by training the four gates independently from that same starting configuration. During these tests, the rail positions were kept fixed and only the eight link lengths could change. A gate was counted as learned if the loss reached $E\leq0.008$ within 600 updates. We selected the geometry with the fewest failed gates, breaking ties first by the smallest worst-case update count and then by the smallest total update count across the four gates.

\Needspace{.64\textheight}

\subsubsection*{\fontsize{10bp}{12bp}\selectfont Supplementary Note 2 -- Logic learning in an alternative five-link unit}\label{sn:2}
\addcontentsline{toc}{subsection}{Supplementary Note 2 -- Logic learning in an alternative five-link unit}

When constructing self-learning mechanism networks, alternative unit topologies are also possible, as illustrated in Supplementary Fig.~\ref{figS3}a. In this design, the horizontal displacements of nodes 1 and 2 serve as inputs, while the horizontal displacement of node 6 serves as the output. Nodes 1--4, together with links $\ell_1$--$\ell_3$, form the minimal two-input, one-output structure shown in Supplementary Fig.~\ref{figS2}a. Nodes 4--6 and links $\ell_4$ and $\ell_5$ form an inverter. Nodes 1, 2, 4, and 6 slide along horizontal rails, whereas node 5 slides along a vertical rail. The vertical guide can therefore exert a horizontal reaction and prevents the entire unit from translating rigidly when both inputs advance by the same amount.

\begin{figure}[H]
    \capstart
    \centering
    \includegraphics[width=\linewidth]{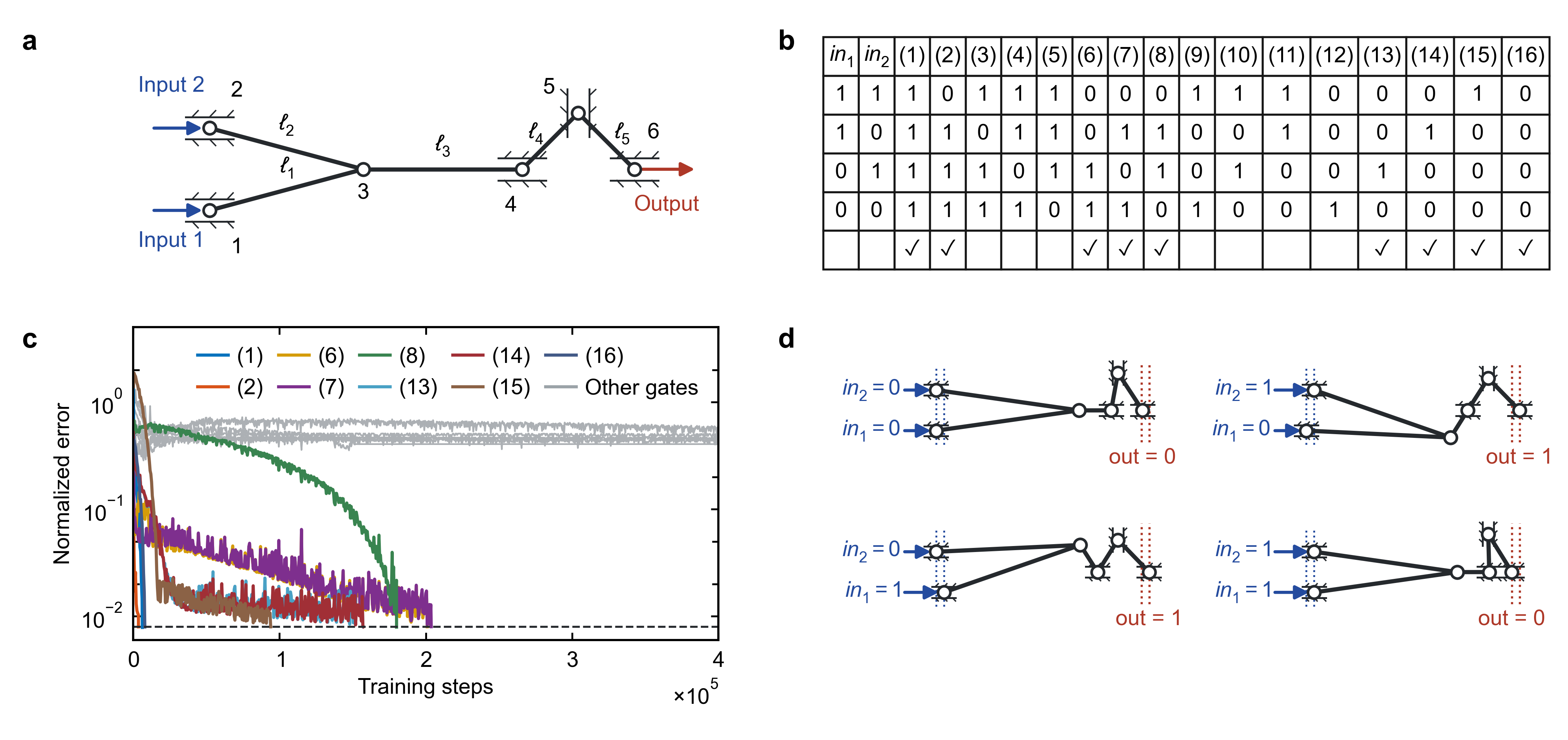}
    \caption{\textbf{Logic learning in an alternative five-link unit.}
        (\textbf{a}) Unloaded configuration. Nodes 1 and 2 are the inputs and
        node 6 is the output. Nodes 1, 2, 4, and 6 move on horizontal rails,
        and node 5 moves on a vertical rail.
        (\textbf{b}) Truth tables for the 16 Boolean functions of two inputs.
        Check marks indicate gates that reached the training criterion.
        (\textbf{c}) Normalized error versus loading attempt for all 16 gates.
        Colored curves reached the dashed threshold, $E=0.008$.
        (\textbf{d}) Final configurations of the unit trained on XOR.}
    \label{figS3}
    \addcontentsline{toc}{subsubsection}{Supplementary Fig. 3}
\end{figure}

We used isostatic equilibrium propagation (IEP) to train the five-link mechanism separately on each of the 16 Boolean functions of two inputs and one output (Supplementary Fig.~\ref{figS3}b). All runs started from the same unloaded configuration shown in Supplementary Fig.~\ref{figS3}a. The initial lengths of links $\ell_1$--$\ell_5$ were 1, 1, 1, 0.5, and 0.5 in model units, respectively. The initial angle between links $\ell_1$ and $\ell_2$ at node 3 was $30^\circ$, and that between links $\ell_4$ and $\ell_5$ at node 5 was $90^\circ$.

During training, one of the four input combinations was selected at random for each loading attempt. The same sequence of input combinations was used for all 16 gates. Input displacements of 0 and $\Delta_{\mathrm{in}}=0.1$ represented binary 0 and 1, respectively. Relative to the initial output position at input $(0,0)$, the target output displacements were $-0.5\Delta_{\mathrm{in}}$ for binary 0 and $+0.5\Delta_{\mathrm{in}}$ for binary 1. The output was displaced toward its target by up to $0.02\Delta_{\mathrm{in}}$ per loading attempt. Training stopped when the normalized error over the four input combinations reached $E<0.008$, or after 400{,}000 loading attempts. Nine gates reached the threshold: (1), (2), (6), (7), (8), (13), (14), (15), and (16), as indicated by the check marks in Supplementary Fig.~\ref{figS3}b.

Among these, gate (2) corresponds to NAND, which is functionally complete: arbitrary Boolean functions can be constructed solely from networks of NAND gates. The ability of a single five-link unit to learn NAND therefore suggests a possible route to functional completeness in networks assembled from such units. Gate (8) corresponds to XOR, a nonlinear logic operation for which the output is high when exactly one input is high. Supplementary Fig.~\ref{figS3}d illustrates how the same set of learned link lengths produces the four XOR responses: a low output for $(0,0)$ and $(1,1)$, and a high output for $(0,1)$ and $(1,0)$.

The learning rates varied substantially across gates (Supplementary Fig.~\ref{figS3}c). Starting from the same initial geometry, gates (1), (2), and (16) reached the error threshold after 6{,}181, 3{,}520, and 7{,}883 loading attempts, respectively, whereas XOR required 180{,}029 attempts. The other seven gates remained above threshold after 400{,}000 attempts. A more careful choice of the initial configuration, for example by selecting a geometry across several target gates as in Supplementary Fig.~\ref{figS2}, may help balance learning efficiency across gates. We leave this optimization for future work.

The comparison with the basic unit used in the main text highlights a trade-off between the logic functions available to an individual unit and the transmission of the learning signal between units. In the main-text unit at $\varphi=0^\circ$, the horizontal guides permit a common displacement of both inputs to pass through to the output. This arrangement preserves horizontal load transmission across successive units, but the common-translation constraint restricts the individual unit to four Boolean mappings under the encoding used in the main text. In the five-link design, the vertical guide at node 5 relaxes this constraint. The unit learned nine of the 16 gates under the training conditions examined here, including the functionally complete NAND gate and the nonlinear XOR gate, both of which are excluded by the common-translation constraint of the main-text unit. Therefore, the choice of unit depends on the application. The five-link unit can learn a wider range of logic functions on its own, including NAND and XOR. In this work, we aimed to train larger networks and chose the unit with horizontal guide rails for the main-text experiments and simulations. These rails do not exert a horizontal reaction force, allowing the horizontal training load to be transmitted from one unit to the next.

\subsubsection*{\fontsize{10bp}{12bp}\selectfont Supplementary Note 3 -- Learning prescribed displacement curves}\label{sn:3}
\addcontentsline{toc}{subsection}{Supplementary Note 3 -- Learning prescribed displacement curves}

Since the input and output displacements of a mechanism are continuous, the same learning rule used for binary logic operations can be applied to prescribe motion over an entire input stroke. This capability is useful in robot motion design, where a prescribed actuator stroke must generate a desired output motion.

For curve fitting, we used a single-input, single-output mechanism comprising an input preprocessing layer followed by seven layers with alternating numbers of basic units. The preprocessing layer supplied the input displacement in both its original and inverted forms. Odd-numbered layers contained one basic unit and even-numbered layers contained two. Starting from the same initial geometry, we trained the mechanism independently on a double-peaked target and a sigmoid target (Fig.~\ref{fig:fig4}d). The double-peaked curve requires the output to reverse direction as the input advances, whereas the sigmoid requires the output displacement to change most steeply near the middle of the stroke.

Let $u=x_{\mathrm I}/\Delta_{\mathrm{in}}$ denote the normalized input displacement, with $0\leq u\leq 1$. For the double-peaked curve, the target output displacement was $x_{\mathrm O}^{t}(u)=\Delta_{\mathrm{in}}\,p(u)$, where $p(u)$ is the shape-preserving piecewise cubic Hermite interpolant (PCHIP) through the seven equally spaced control points $(j/6,a_j)$, with $j=0,\ldots,6$ and $(a_0,\ldots,a_6)=(0.12,\,1.00,\,0.68,\,0,\,0.63,\,0.50,\,0.26)$. For the sigmoid curve, the target output displacement was $x_{\mathrm O}^{t}(u)=\Delta_{\mathrm{in}}\bigl(0.1+0.8/[1+\exp(-10(u-0.5))]\bigr)$.

For each target curve, we trained the mechanism for 200,000 loading attempts. Before the first attempt, we selected seven training positions from a uniform grid of 601 input positions spanning the whole stroke. We first chose the two endpoints. We then chose the remaining five positions one at a time, each time selecting the point at which the target curve deviated most from the piecewise linear interpolation through the target values at the positions already chosen. These seven positions remained fixed throughout the first 80,000 loading attempts.

We added more training positions after 80,000 and 140,000 loading attempts. After 80,000 attempts, we retained the original seven positions and added six more. The 13 positions remained fixed for the next 60,000 attempts. At step 140,000, we added 12 positions and used all 25 for the remaining 60,000 attempts. For each expansion, we considered the configurations recorded during the preceding stage for which all 601 inputs were reachable. We selected the configuration with the lowest root-mean-square error (RMSE) on that grid and used its response to rank candidate positions by absolute output error. We added positions in order of decreasing error, keeping all training positions at least $0.02\Delta_{\mathrm{in}}$ apart, and resumed training from the selected configuration.

At each loading attempt, we selected a training position using one of two equally probable sampling strategies: uniform sampling or sampling weighted by recent errors. The weight for each position was its mean error before loading over the most recent 32 requests at that position, using all available requests when there were fewer than 32. We computed this error as the Euclidean norm of two displacement differences: the difference between the requested and reached input positions, and the difference between the actual output and the target output for the requested input. Both differences were normalized by $\Delta_{\mathrm{in}}$. We applied a displacement load to the output node toward its target (with magnitude
$|\Delta x_{\mathrm O}|=\min\!\left(|x_{\mathrm O}^{t}-x_{\mathrm O}|,\,d_{\max}\right)$).
The maximum loading increment $d_{\max}$ was $0.05\Delta_{\mathrm{in}}$ for the first 80,000 attempts, $0.02\Delta_{\mathrm{in}}$ for the next 60,000, $0.01\Delta_{\mathrm{in}}$ for the next 40,000 and $0.004\Delta_{\mathrm{in}}$ for the final 20,000.

We used this staged loading procedure to learn the overall shape of the target curve first and then refine the response where the largest errors remained. The initial seven positions captured the main variations in the prescribed curve. Once the mechanism had learned an approximate response, its deviations from the target guided the choice of additional training positions. Retaining the earlier positions kept the full input stroke represented throughout training, while reducing the maximum loading increment allowed finer adjustments to the output response in the later stages.

We evaluated the response on the 601-position grid every 1,000 loading attempts. To obtain the learned curves in Fig.~\ref{fig:fig4}d, we selected the configuration with the lowest RMSE among the recorded configurations trained with 25 positions for which all 601 inputs were reachable. In the event of a tie, we selected the earliest such configuration. The selected configurations occurred at step 142,000 for the double-peaked target and step 183,000 for the sigmoid target. The solid curves show the learned responses evaluated at the 601 input positions, and the dashed curves show the prescribed targets. To quantify agreement throughout the full input stroke, we evaluated each selected configuration on a separate grid consisting of the midpoints of 1,536 equal input intervals. The RMSE based on this grid, normalized by $\Delta_{\mathrm{in}}$, was $0.0513$ for the double-peaked curve and $0.00712$ for the sigmoid curve.

\subsubsection*{\fontsize{10bp}{12bp}\selectfont Supplementary Note 4 -- Classification of two intertwined spiral curves}\label{sn:4}
\addcontentsline{toc}{subsection}{Supplementary Note 4 -- Classification of two intertwined spiral curves}

We trained a two-input, single-output mechanism network to classify two intertwined spiral curves (Fig.~\ref{fig:fig4}e). The input preprocessing layer supplied both input displacements in their original and inverted forms and was followed by seven layers containing 3, 4, 3, 2, 3, 2 and 1 basic units, respectively. The two input displacements encoded the coordinates of each point, and the position of a single output slider provided the mechanical readout for classification.

The first spiral was defined by $(x,y)=(\theta\cos\theta,\theta\sin\theta)$, with 500 values of $\theta$ sampled uniformly from $[0.2\pi,2.7\pi]$. Reflecting these points through the origin gave the 500 points of the second spiral. We rescaled each coordinate across the combined set to $[0,\Delta_{\mathrm{in}}]$ and applied the resulting coordinates as the two input displacements. The target output displacement was 0 for the first spiral and $\Delta_{\mathrm{in}}$ for the second.

We trained the network for 500,000 loading attempts. In each attempt, an input was drawn uniformly or with a probability weighted by its recent loading errors, with the same probability of choosing the two sampling rules. When the output differed from its target by more than \(0.5\Delta_{\mathrm{in}}\), we displaced it by \(0.025\Delta_{\mathrm{in}}\) toward the target. Otherwise, the prescribed output displacement was zero. To evaluate classification, we applied all 1,000 inputs to the same network configuration and read the class directly from the output slider. An input was correctly classified if it was reachable and its output displacement was below $0.5\Delta_{\mathrm{in}}$ for the first spiral or above this threshold for the second. Unreachable inputs and outputs exactly at the threshold were counted as incorrect.

We evaluated the classification accuracy at intervals of 200 loading attempts, starting at step~1. The training accuracy increased from 49.6\% at initialization to a recorded peak of 99.2\% (Extended Data Fig.~\ref{fig:ed1}a). This peak was reached at steps 478,801, 479,001, 483,001 and 495,801. Figure~\ref{fig:fig4}e shows the output displacements at the last of these four configurations, for which all 1,000 input points were reachable. At the end of 500,000 loading attempts, the classification accuracy was 97.9\%.

To understand how the mechanism network solves this task layer by layer, we performed a linear probe analysis \cite{AlainBengio2016}. We asked how well the two spirals could be separated using the input coordinates or the output displacements of each layer alone. For each multidimensional representation, we fitted linear support vector machines and logistic regression models over 30 ridge penalties to obtain candidate projection directions. Along each direction, we sorted the projected values and evaluated every distinct threshold partition with both class assignments, keeping the tied values together. We report the highest accuracy obtained on the fitting samples across these directions and thresholds. For layer~7, we applied the same threshold search directly to the single output displacement. We repeated the analysis at initialization and at steps 100,000, 200,000, 300,000 and 495,801 (Extended Data Fig.~\ref{fig:ed1}b). The input probe used all 1,000 points. The layer probes used the 979 reachable points at step 100,000 and all 1,000 points at the other four steps.

Two observations emerge. First, the two intertwined spirals were difficult to separate in the input plane, where the linear probe only correctly classified $61.2\%$ of all points. Comparing the five stages of training shows that separability changed at different times in different layers (Extended Data Fig.~\ref{fig:ed1}b). Layer~2 showed much of its improvement within the first 100,000 loading attempts, whereas the largest increase in layer~6 occurred late in training. In several intermediate layers, gains at one stage were followed by declines at another, even as the output became progressively easier to classify. This pattern suggests that the network actively adapts to the classification task during training, adjusting the relative contributions of its layers to achieve its best overall classification performance at the output.

Second, examining the trained network at peak accuracy suggests that the solution emerges from the collective contribution of the entire multilayer network. As the input displacements propagated through successive layers, the two spirals gradually unwound and became easier to separate (Extended Data Fig.~\ref{fig:ed1}b,c). The final two layers built on the separation already evident in the intermediate layers and together produced the largest gain in probe accuracy. By the output layer, a fixed threshold on a single slider correctly classified $99.2\%$ of the inputs.

To visualize how the network transforms the two spirals, we performed a principal component analysis (PCA) on the centered output displacements of each layer at step 495,801, separately (Extended Data Fig.~\ref{fig:ed1}c). The first two principal components of layer~0 retain the intertwined shape of the input curves. The curves begin to unwind in the subsequent layers, although portions of the two classes still overlap in these projections. By the final layer, most inputs from the two spirals occupy distinct ranges of the single output displacement. In this last panel, horizontal position represents the first principal component of the scalar output, and the two rows identify the true classes. Together, the layer displacements show how the mechanism transforms two intertwined input curves into a response that can be read from the position of one slider.

\subsubsection*{\fontsize{10bp}{12bp}\selectfont Supplementary Note 5 -- Classification of Iris species}\label{sn:5}
\addcontentsline{toc}{subsection}{Supplementary Note 5 -- Classification of Iris species}

To examine whether the mechanical readout could extend to a real-world classification task involving more than two classes, we applied isostatic equilibrium propagation to the classical Iris flower classification problem. The Iris dataset~\cite{FisherIris1936} contains three species, \textit{Iris setosa}, \textit{Iris versicolor} and \textit{Iris virginica}, each described by four geometric features, namely sepal length, sepal width, petal length and petal width. Extended Data Fig.~\ref{fig:ed2}a illustrates the relationship between normalized sepal length and petal length for the three species. All four features were used as inputs to the mechanism network, and the predicted class was determined from the position of a single output slider.

The mechanism network used for flower classification consists of a preprocessing layer followed by seven layers containing 7, 6, 5, 4, 3, 2 and 1 basic units, respectively. Before training, each geometric feature was scaled to the interval $[0,\Delta_{\mathrm{in}}]$ using its minimum and maximum across all 150 samples. The four resulting values for each flower were then applied as displacements to the four input nodes. Taking the initial position of the output node as a reference, we set the target output displacement $x_{\mathrm O}^{t}$ to $0$, $0.5\Delta_{\mathrm{in}}$ and $\Delta_{\mathrm{in}}$ for setosa, versicolor and virginica, respectively.

During training, the output node was displaced toward the target for the selected sample. The displacement increment was limited to $0.04\Delta_{\mathrm{in}}$. When the remaining distance to the target was smaller than this limit, the applied increment equaled the remaining distance. To evaluate classification, we counted a sample as correct if its input configuration was reachable and the output displacement satisfied $|x_{\mathrm O}-x_{\mathrm O}^{t}|<\Delta_{\mathrm{in}}/4$. Unreachable inputs and outputs exactly at the tolerance boundary were counted as incorrect.

The Iris dataset contains 150 samples, with 50 samples per species. We used a fixed set of 30 samples from each species for training (90 samples in total) and the remaining 20 from each species for testing (60 samples in total). At each of 200,000 loading attempts, one sample was selected uniformly at random from the training set. Extended Data Fig.~\ref{fig:ed2}b shows the evolution of classification accuracy on both sets. The curves show the accuracies at intervals of 100 loading attempts. The star marks step 198,754, the first step in the full training trajectory at which the network correctly classified all 90 training samples. With the link lengths fixed at this configuration, the network also correctly classified 55 of the 60 test samples ($91.7\%$).

Extended Data Fig.~\ref{fig:ed2}c shows the normalized output displacements of the trained network for all 90 training samples at step 198,754. The first 30 inputs correspond to setosa, the middle 30 to versicolor, and the final 30 to virginica. The shaded bands indicate the accepted output ranges around the three normalized target displacements of $0$, $0.5$, and $1$. All 90 output displacements fall within the respective target intervals. Thus, the trained mechanism maps the four geometric measurements of each flower to a single slider displacement from which its species can be read.

\subsubsection*{\fontsize{10bp}{12bp}\selectfont Supplementary Note 6 -- Effect of network depth on learning performance}\label{sn:6}
\addcontentsline{toc}{subsection}{Supplementary Note 6 -- Effect of network depth on learning performance}

A shallow mechanism network has relatively few adjustable link lengths, which limits the range of input--output relations it can realize. Adding layers can ease this limitation, but the additional freedom improves accuracy only if the link lengths can be adjusted appropriately during training. We therefore tested how network depth affects the responses a mechanism can learn. We examined two tasks: learning multi-output Boolean mappings and fitting continuous displacement curves (Extended Data Fig.~\ref{fig:ed3}). In both tasks, the depth $N$ denotes the number of basic-unit layers following input preprocessing.

For logic tasks, we varied $N$ from 0 to 11 while keeping the network width fixed at four displacement channels (Extended Data Fig.~\ref{fig:ed3}a). The preprocessing layer supplied each of the two binary inputs in both its original and inverted forms. Each subsequent layer contained three eight-link units, each driven by a neighboring pair of channels from the preceding layer. A boundary link carried the fourth channel forward, alternating between the left and right sides in successive layers. At $N=0$, the four displacements produced by preprocessing served directly as the outputs. At $N\geq1$, the outputs were read from the final basic-unit layer.

At every depth, we trained the network separately on the same 200 randomly selected Boolean mappings. Each mapping prescribed four output bits for each of the four possible input pairs. We counted a mapping as learned once at least ten loading attempts had been made and the normalized error over all input pairs and outputs had reached $E\leq0.024$. By 50,000 attempts, the network with $N=6$ had learned 154 of the 200 mappings ($77\%$), compared with 26 ($13\%$) at $N=11$. By 200,000 attempts, these counts had risen to 197 ($98.5\%$) and 144 ($72\%$), respectively. Thus, even with four times as many loading attempts, the deeper network had learned fewer mappings than the six-layer network had learned at 50,000 attempts. For these tasks, adding layers beyond an intermediate depth substantially increased the loading budget needed to learn a comparable fraction of the mappings.

For curve fitting, we used single-input, single-output networks with the same layered architecture as in Fig.~\ref{fig:fig4}d. The preprocessing layer supplied the input displacement in its original and inverted forms. Odd-numbered layers contained one eight-link unit and even-numbered layers contained two. We tested $N=1,3,5,7,9,11,13,$ and $15$, so that increasing $N$ by two added one layer of each type and the final layer always contained a single unit driving the output slider. At each depth, we trained the network separately on three target profiles proportional to $\sin(\pi u)$, $\sin(2\pi u)$, and $\sin(3\pi u)$, where $u=x_{\mathrm I}/\Delta_{\mathrm{in}}$. Each target started at zero and was scaled to a unit peak-to-peak range. We used the same 20 random seeds at every depth. Training progressed through four stages with 7, 13, 25, and 25 training positions, respectively, selected as described in Supplementary Note~\hyperref[sn:3]{3}. The four stages ended after 120,000, 210,000, 270,000 and 300,000 loading attempts, respectively. Independently of these stage boundaries, we evaluated the normalized output after 50,000, 100,000, 200,000 and 300,000 attempts at 1,536 positions on a separate grid, assigning a squared error of one to each unreachable input. Extended Data Fig.~\ref{fig:ed3}b shows the median root-mean-square error (RMSE) across the 20 runs at each depth and budget.

Increasing depth from a single layer to an intermediate number of layers generally reduced the fitting error. The benefit of further layers depended on both the target and the loading budget. For $\sin(\pi u)$, the lowest median RMSE occurred at $N=5$ after 50,000 attempts and at $N=15$ after 300,000 attempts. For $\sin(2\pi u)$ and $\sin(3\pi u)$, the lowest median RMSE at 300,000 attempts occurred at $N=5$. The insets show the best individual fit found for each target across all depths, seeds, and loading steps.

One possible explanation for this dependence on the loading budget follows from the way IEP updates the mechanism. Figure~\ref{fig:fig3} shows that deformation produced by a single output load can reach distant layers. However, each load addresses only one input, while the updated link lengths determine the responses to all inputs. Even when the deformation reaches every layer, an adjustment that improves the response to the selected input can increase the error at another. A deeper network has more adjustable lengths to coordinate across inputs and may therefore require more loading attempts to make use of its additional degrees of freedom.

These results suggest a trade-off between expressivity and ease of learning. While adding layers provides additional degrees of freedom for realizing complex responses, it also increases the number of link lengths to be learned. The optimal network depth therefore depends on both the complexity of the target mapping and the available loading budget. This trade-off is particularly relevant to in situ programming, where learning proceeds through physical loading steps and the number of such steps is practically limited. Nevertheless, relatively shallow networks can already exhibit considerable expressivity, as demonstrated by the nonlinear motion design and spiral classification tasks in Fig.~\ref{fig:fig4}d,e.

\paragraph*{Supplementary Video 1.}\label{sv:1}\addcontentsline{toc}{section}{Supplementary Video 1.}
\textbf{Self-learning in a linkage--hinge network by manual loading at the output node.}
Before training, the free output is 0 for input 00 and 1 for input 11, while the two mixed inputs give undetermined outputs. The operator then displaces the output slider toward the target for the applied input pair. A slow-motion close-up and a before-and-after comparison show the shift of the threaded rod relative to its sleeve during one link-length update. The mechanism is trained successively on AND, OR, $C=A$, and $C=B$. After each training stage, the hand is removed and the output is read based on the right edge of the freely moving slider.

\paragraph*{Supplementary Video 2.}\label{sv:2}\addcontentsline{toc}{section}{Supplementary Video 2.}
\textbf{Self-learning in a linkage--hinge network through automated loading at the output node.}
In four independent experiments (Fig.~\ref{fig:fig1}g), the mechanism learns AND, OR, $C=A$ and $C=B$. During the first AND loading step, the stepper actuator moves the output slider 6.0~mm to the left. A close-up shows the threaded rod sliding relative to its sleeve as the link's free length changes. The output clutch then releases. The table shows target outputs during training and final measured outputs for all four input pairs. For each recording, we applied the calibration offset determined from the final cycle to all cycles before assigning binary outputs.

\paragraph*{Supplementary Video 3.}\label{sv:3}\addcontentsline{toc}{section}{Supplementary Video 3.}
\textbf{A single linkage--hinge network alternating between AND and OR.}
The same mechanism is successively trained on AND, OR, AND, and OR, as in Fig.~\ref{fig:fig1}h. Each stage shows the measured free responses in its first cycle, the target truth table during loading, and the measured free responses in its final cycle. The video ends with the four measured outputs of the final OR stage. As in Supplementary Video~\hyperref[sv:2]{2}, we determined a separate constant shift from the final cycle of each recording and applied it to all cycles.

\renewcommand{\bibsection}{\subsection*{Supplementary References}\label{si:references}\addcontentsline{toc}{section}{Supplementary References}}
\renewcommand{\bibcommenthead}{\setcounter{NAT@ctr}{40}}
\makeatletter
\let\originalbibsetup\@bibsetup
\renewcommand{\@bibsetup}[1]{\originalbibsetup{43}}
\makeatother
\AddToHookNext{env/thebibliography/begin}{\interlinepenalty=10000\relax}

\end{document}